\documentclass[sigconf,nonacm]{acmart}
\AtBeginDocument{%
  }

\setcopyright{acmlicensed}
\copyrightyear{20}
\acmYear{2018}
\acmDOI{XXXXXXX.XXXXXXX}
\acmConference[Conference acronym 'XX]{Make sure to enter the correct
  conference title from your rights confirmation email}{June 03--05,
  2018}{Woodstock, NY}
\acmISBN{978-1-4503-XXXX-X/2018/06}

\usepackage{xcolor}
\usepackage{graphicx}
\usepackage{amsmath}
\usepackage{multirow}
\usepackage{subcaption}
\usepackage{cleveref}
\usepackage{array}
\usepackage{enumitem}
\usepackage{float}
\usepackage{makecell}
\usepackage{xcolor}
\usepackage{framed}
\usepackage{listings}

\definecolor{shadecolor}{HTML}{E2E8F0}

\lstdefinestyle{sysprompt}{
  basicstyle=\ttfamily\footnotesize,
  breaklines=true,
  breakatwhitespace=false,
  columns=fullflexible,
  frame=single,
  framesep=6pt,
  backgroundcolor=\color{gray!8},
  xleftmargin=0pt,
  xrightmargin=0pt,
  showstringspaces=false,
  upquote=true
}

\begin{document}


\title[AI Usage Limits and Token Anxiety]{AI Usage Limits and Token Anxiety: The Effects of Resource Visibility on Model Selection, Prompting, and Trust in AI Recommendations}

\author{Felicia Fang-Yi Tan}
\orcid{0000-0001-7837-174X}
\affiliation{
\department{Tandon School of Engineering}\institution{New York University}
\city{New York}
\state{New York}
\country{USA}}
\email{felicia.tan@nyu.edu}

\author{Sandeep Avula}
\affiliation{
\institution{Microsoft}
\city{Seattle}
\state{Washington}
\country{USA}}
\email{asandeepc@gmail.com}

\author{Oded Nov}
\orcid{0000-0001-6410-2995}
\affiliation{
\department{Tandon School of Engineering}\institution{New York University}
\city{New York}
\state{New York}
\country{USA}}
\email{onov@nyu.edu}


\renewcommand{\shortauthors}{Tan et al.}

\begin{abstract}

AI use is among the fastest-growing categories of technology expenditure, and providers have increasingly imposed token budgets and usage limits on users. How users experience, work around, and want to be informed about limits remains understudied. Through a survey of frequent AI users ($N=953$), we show that users manage AI resource constraints reactively (recovering post-disruption) more than proactively. Deriving four design challenges, we built a proof-of-concept chat interface featuring persistent AI resource tracking, message cost estimation, and explainable model recommendations. An experimental evaluation ($N=135$) revealed that resource visibility significantly increased token anxiety, model-switching, and exploratory behavior without reducing resource expenditure or changing prompting strategy. While users generally trusted model recommendations, they infrequently adopted them. Together, these results demonstrate that resource visibility does not directly translate to resource manageability. We conclude with implications for resource-visible LLM interfaces and design recommendations to support users under resource constraints.

\end{abstract}






\maketitle

\section{Introduction}
    
    Deploying generative AI tools at scale incurs substantial compute and infrastructure expenditures~\cite{zhu_ai_2026}. Providers pass these costs on to users by metering total usage through rate limits and token budgets, and by offering tiered access to models that trade capability against cost~\cite{openai_chatgpt_2026, anthropic_usage_2026, google_gemini_2026, bergemann_economics_2025}. These cost-containment strategies shift the burden of resource management onto end users, leaving them to navigate usage quotas while introducing friction into daily AI-mediated work. A user who hits a rate limit mid-task (\emph{``You're out of usage credits; wait until 3:00 PM''}) might feel forced to switch platforms and rebuild session context, downgrade to a model with insufficient reasoning capability, or pause work entirely. This burden exposes a gap between backend system capabilities and user interfaces. While server-side infrastructure leverages automated harness systems to dynamically route prompts along a cost-performance Pareto frontier~\cite{ong_routellm_2025, chen_frugalgpt_2024}, most consumer interfaces leave users to navigate these optimization decisions on their own. Without system telemetry (e.g., real-time indicators of resource consumption and capacity), users must estimate token consumption, evaluate model fit, and manage quota limits while simultaneously executing primary work.

    Drawing on Mullainathan and Shafir's concept of a \emph{bandwidth tax}~\cite{mullainathan_scarcity_2013}, in which tracking a scarce resource consumes attention that would otherwise go toward the primary task, we conceptualize the burden of managing an AI resource constraint as an \emph{opacity tax}: the cognitive and operational effort required to monitor, anticipate, and work around hidden system constraints. We refer to the affective strain and persistent fear of mid-task rate limit disruptions as \emph{token anxiety}. While core HCI principles advocate for continuous visibility of system status~\cite{nielsen_usability_1994} and resource consumption~\cite{froehlich_design_2010}, applying these principles to LLM interfaces introduces distinct challenges. Unlike deterministic metered systems, where unit cost scales predictably with each action, a language model's output is variable-length and probabilistic, often leaving users to estimate cost from intuition.

    Model selection presents an additional decision burden. Users must evaluate whether a prompt requires a high-capability model or can be handled adequately by a lower-cost tier. Resolving this requires aligning task demands with model capabilities under resource constraints, often with minimal feedback until AI credits are expended. While prior research in explainable AI (XAI) has examined how exposing model reasoning affects user overreliance and cognitive effort~\cite{vasconcelos_explanations_2023} or how disclosing AI involvement influences perceived trustworthiness~\cite{jakesch_ai-mediated_2019}, transparency regarding AI resource constraints (i.e., usage costs and decisional trade-offs) remains understudied.

    To investigate these dynamics, our first research question asks: \emph{\textbf{How do users experience, adapt to, and want to be informed about the usage limits of AI tools? (RQ1)}}. We surveyed $N=953$ regular AI users ($\geq$5 hours/week) to examine how resource constraints are managed in practice. Adapting Zimmerman's self-regulated learning framework~\cite{zimmerman_becoming_2002}, we organize user behaviors across three temporal phases: \emph{pre-task anticipation}, \emph{in-task regulation}, and \emph{post-disruption recovery}. Findings indicate that 94\% of users encounter usage limits, relying far more on reactive post-disruption recovery strategies (e.g., summarizing context for migration into a new chat) than on pre-task anticipatory or in-task regulatory strategies. Requests for improved communication centered predominantly on continuous resource visibility and advance warnings, with a smaller group requesting per-prompt consumption estimates or personalized usage guidance.
    
    Building on these insights, we derived four design challenges and sought answers to two subsequent questions: \emph{\textbf{How does making AI resource state visible affect users' resource expenditure, prompting strategy, and cognitive and affective experience of working under a usage limit? (RQ2)}} and \emph{\textbf{How do users respond to a model recommendation layered on that visibility, in their model-switching behavior, sense of control, and trust in the suggestion? (RQ3)}} To answer these questions, we developed an interactive LLM interface featuring credit tracking, live pre-send cost estimation, and explainable model recommendations (Section~\ref{sec:system}). We evaluated this prototype through a controlled experiment ($N=135$) across three conditions: resource opacity (\textsc{Resource-Opaque}), resource visibility (\textsc{Resource-Visible}), and resource visibility with a model recommender (\textsc{Resource-Visible + Recommendation}).
    
    Results highlight that making resource availability visible significantly increased user anxiety and model-switching behavior, with no detectable change in prompting strategy or resource expenditure. While adding explainable model recommendations provided guidance that elicited moderately high trust ratings, users acted upon them infrequently in their subsequent prompt (13.5\%). Together, our findings indicate that providing in-situ information about resource availability does not in itself help users to manage it effectively.

    This work makes three primary contributions:
    \begin{enumerate}[nosep]
        \item A large-scale survey ($N=953$) of how AI users adapt to resource constraints, demonstrating a reliance on reactive recovery over proactive regulation and establishing four core design challenges.
        \item The design and experimental evaluation ($N=135$) of a resource-visibility interface prototype, showing that visibility increases token anxiety and model-switching behavior with no significant differences in resource expenditure.
        \item Design implications for building AI interfaces that support resource management under usage constraints.
    \end{enumerate}

\section{Related Work}
\label{sec:related-work}

We draw on three bodies of research: (1) how system state is made visible, and why a probabilistic, metered resource complicates that; (2) the cost of working under an invisible constraint, and the affective strain it produces; and (3) mixed-initiative interaction, which frames whether a system should advise or act.

\vspace{-8pt}
\subsection{Visibility of Resource State in AI Systems}

Nielsen's heuristics~\cite{nielsen_usability_1994} call for continuous visibility of system status, and the eco-feedback literature establishes that making an otherwise invisible resource, such as electricity or water consumption, visible in real time can shift behavior~\cite{froehlich_design_2010}. Yet visibility alone is not sufficient. Personal-informatics research finds that even engaged users struggle to draw meaningful conclusions from the data they collect, with reflection identified as a distinct barrier rather than an automatic consequence of display~\cite{li_stage-based_2010}. A further design question is how much attention that visibility should demand: calm technology~\cite{weiser_designing_1996} distinguishes information that sits at the periphery of attention from information that interrupts it, a distinction later formalized as a design dimension of ambient systems~\cite{pousman_taxonomy_2006, mankoff_heuristic_2003}.

Both questions presuppose that a resource's state can be determined in the first place. Unlike stable metered resources, the cost of an LLM prompt is not fully knowable until generation completes. A growing line of research addresses this by predicting response length before generation~\cite{zheng_response_2023, jin_s3_2023, qiu_efficient_2024}, but this work remains backend-facing: predictions are consumed by a scheduler to optimize batching, memory allocation, or job ordering, and never reach the person who sent the prompt. Meanwhile, work on how people experience LLM-assisted knowledge work treats resource constraints as one usability friction among many rather than as a variable under study~\cite{brachman_how_2024}. To our knowledge, no work asks what happens when a backend-grade cost estimate is surfaced to the user whose task it directly describes.

\vspace{-8pt}
\subsection{Working Under an Invisible Constraint}

Bødker's account of breakdowns in activity theory~\cite{bodker_applying_1995} explains why invisible constraints are costly. A tool is normally transparent during skilled use; a breakdown, in which the tool behaves differently than anticipated, makes the tool itself the object of attention. An unannounced usage limit is a breakdown in precisely this sense, and it arrives at the worst possible moment: interruptions mid-task, rather than at a natural boundary, cost measurably more in completion time, errors, and anxiety~\cite{bailey_need_2006}, and unfinished tasks leave attention residue that impairs subsequent work~\cite{leroy_why_2009}. 

Making a constraint visible does not straightforwardly remove this cost. Mullainathan and Shafir's bandwidth tax~\cite{mullainathan_scarcity_2013} holds that tracking a scarce resource consumes attention that would otherwise serve the primary task, a burden their studies find can degrade unrelated cognitive performance substantially. Under a visible budget, the resource is no longer invisible, but it is continuously present. Existing instruments do not capture the resulting strain. Technology- and AI-anxiety scales measure apprehension about a system's competence, complexity, or societal consequences~\cite{wang_development_2022}, whereas the strain we observe is resource-specific: a user confident in both the model and their own prompting can still be anxious about exhausting a finite allowance. We name and measure this as \emph{token anxiety}.

Alongside this affective cost sits an operational one. Alcaras and Ricci~\cite{alcaras_configuration_2025} document the \emph{configuration work} of making a generic system usable for a specific task, including breaking work into units the system can process. Their account attributes this overhead to task-agnostic system design, not resource scarcity, which is what we examine.

\vspace{-8pt}
\subsection{Guidance Versus Automation in Model Selection}

Horvitz's principles of mixed-initiative interaction~\cite{horvitz_principles_1999} frame the question our recommendation engine answers: when should a system act on a user's behalf, and when should it surface a suggestion instead. Amershi et al.~\cite{amershi_guidelines_2019} operationalize this into eighteen guidelines validated against 20 commercial AI products, several of which our design instantiates, including making system behavior explainable and supporting efficient dismissal.

Automated routing systems resolve the act-or-defer question by acting, dispatching each query via a learned policy and removing the choice from the user~\cite{ong_routellm_2025}. Whether users accept such delegation is contested: people can be averse to algorithmic judgment, particularly after observing it err~\cite{dietvorst_algorithm_2015}, yet also defer to algorithmic advice over human advice in other settings, with expertise reducing that deference~\cite{logg_algorithm_2019}. BELLA~\cite{okamoto_trust_2026} addresses transparency in this space directly, selecting among models under a budget constraint with natural-language rationale, but targets a practitioner's deployment decision rather than a live, turn-by-turn user choice. Wiesenfeld and Nov~\cite{wiesenfeld_autonomy_2026} test the preference question most directly relevant to ours, finding across two studies that people prefer complete agency, receiving information only, when the advisor is an AI system, but guided agency, information plus a recommendation, when the same advice comes from a human expert. Our recommendation engine states its reasoning at every nudge, allowing us to examine whether guidance is more acceptable when its basis is disclosed.

Two recent diary studies establish how knowledge workers integrate LLMs into daily workflows. Pyo et al.~\cite{pyo_one_2026} show how users construct primary and secondary tool hierarchies, switching between models to balance task demands, effort, latency, and cost. Complementing this, Oh et al.~\cite{oh_oops_2026} draw on Star's account of infrastructure breakdown~\cite{star_ethnography_1999} to demonstrate how temporary LLM withdrawal reveals deep infrastructural reliance. While these works illuminate macro-level access patterns, less is known about how users navigate dynamic resource depletion in real time. We extend this literature by investigating how session-level constraints (and the real-time visibility of those limits) reshape interaction during task execution.

\section{Survey: How Users Experience AI Usage Constraints}
\label{sec:survey}

To establish baseline behaviors and surface key challenges in managing AI usage limits, we surveyed 953 users, answering \textbf{RQ1: }\emph{How do users experience, adapt to, and want to be informed about the usage limits of AI tools?} Insights are distilled into design challenges that inform the development of an alternative system (Section \ref{sec:system}).

\subsection{Recruitment and Participants}
\label{sec:survey recruitment}
        
We recruited participants via Prolific\footnote{\url{https://prolific.com}} for a survey on AI tool usage. Eligibility was restricted to US adults ($18+$) with fluent English, an established platform record ($\ge 100$ submissions, $\ge 95\%$ approval rate), and at least 5 hours of weekly AI tool use for work or study. Filtering out incomplete responses and those failing attention, authenticity or quality checks, $n=953$ valid responses were retained. Participants were also asked if they were willing to be re-contacted, establishing a recruitment pool for the controlled experiment in Section~\ref{sec:Experiment}. The study was approved by our institutional IRB, and participants were compensated \$3.00~USD (median completion time: 13~min 23~sec). 

Survey participants are identified as P1–P953 throughout. Table~\ref{tab:survey-demographic} summarizes participant demographics, AI access tiers, and primary usage patterns.

        \begin{table}[htbp]
        \centering
        \small
        \setlength{\tabcolsep}{3pt}
        \caption{Participant demographics and AI usage ($n = 953$).}
        \label{tab:survey-demographic}
        \begin{tabular}{@{}lr lr@{}}
        \toprule
        \multicolumn{2}{@{}l}{\textbf{Age}} & \multicolumn{2}{l@{}}{\textbf{Gender}} \\
        \cmidrule(r){1-2} \cmidrule(l){3-4}
        18--24 years old & 9.7\% & Male & 55.6\% \\
        25--34 years old & 30.8\% & Female & 43.5\% \\
        35--44 years old & 31.5\% & Non-binary / 3rd gender & 0.4\% \\
        45--54 years old & 19.0\% & Prefer not to say & 0.4\% \\
        55+ years old & 8.9\% & & \\
        Prefer not to say & 0.1\% & & \\
        \midrule
        \multicolumn{2}{@{}l}{\textbf{Work/Student Status (top 5)}} & \multicolumn{2}{l@{}}{\textbf{AI Access Tier}} \\
        \cmidrule(r){1-2} \cmidrule(l){3-4}
        Full-time employed & 61.7\% & Paid personal sub. & 49.1\% \\
        Part-time employed & 16.1\% & Free tier (no sub.) & 38.5\% \\
        Freelance / self-emp. & 12.8\% & Workplace-provided & 11.0\% \\
        Undergrad. student & 3.6\% & Personal API access & 1.0\% \\
        Unemployed & 2.6\% & & \\
        \midrule
        \multicolumn{2}{@{}l}{\textbf{AI Tools (top 5, multi-select)}} & \multicolumn{2}{l@{}}{\textbf{Primary Use Case (top 5)}} \\
        \cmidrule(r){1-2} \cmidrule(l){3-4}
        ChatGPT & 92.4\% & Research / synthesis & 15.8\% \\
        Gemini & 78.0\% & Business / consulting & 15.8\% \\
        Claude & 56.6\% & Data analysis & 14.3\% \\
        Microsoft Copilot & 40.8\% & Acad./prof. writing & 14.1\% \\
        Meta AI & 24.6\% & Coding / software dev. & 13.3\% \\
        \bottomrule
        \end{tabular}
        \end{table}

 \subsection{Measures}

The survey operationalized the three dimensions of RQ1: how workers \emph{experience}, \emph{work around}, and \emph{want to be informed about} usage limits. All closed-ended item sets (e.g., usage-limit types, adaptation strategies) were iteratively refined through a pilot study (n=30 AI users) to ensure coverage and clarity. The complete survey is available in Appendix~\ref{appendix:study1-survey}.

\paragraph{\textbf{Experience.}} Using binary (Yes/No) items, participants reported on six types of usage limit events encountered while using AI tools for work or study: \emph{hard stops, unnotified model switches, upload limits, generation limits, conversation length limits, and context degradation}. Personal API users (n=10) saw an additional item regarding spending caps. These limit types were identified through a review of usage-limiting behaviors documented across commercial AI tools, and from pilot feedback. Participants also provided open-ended responses for a recalled incident where a limit affected an active task. They described its impact on work efficiency, output quality, and their cognitive or affective state.

\paragraph{\textbf{Working Around Limits.}} To capture how users adapt to resource constraints, we measured the frequency of eleven adaptation strategies (1 = Never to 5 = Always). These strategies were organized using the temporal logic of Zimmerman's self-regulated learning framework~\cite{zimmerman_becoming_2002}, which distinguishes between processes occurring before a task (forethought), during execution (performance), and after performance (self-reflection):

\begin{enumerate}[leftmargin=*, topsep=3pt, itemsep=2pt]
    \item Pre-Task Anticipation: Preparatory or structural practices established prior to active task execution, driven by expected limits (e.g., \emph{Checking Limits First}, \emph{Strategic Timing}, \emph{Task Planning}).
    \item In-Task Regulation: Dynamic, real-time adjustments made to individual prompts or active sessions during execution (e.g., \emph{Active Monitoring}, \emph{Task Splitting}, \emph{Strategic Omission} of details in a prompt).
    \item Post-Disruption Recovery: Reactive repair practices initiated after a limit breaks workflow continuity (e.g., \emph{Tool Switching}, \emph{Context Summarization} to migrate into a new session). Rather than self-reflecting on past performance (as in Zimmerman's framework), users act to restore task momentum.  
\end{enumerate}

 \paragraph{\textbf{Wanting to be Informed.}} To contrast \textit{when tools currently communicate limits} against \textit{when that information would be most actionable}, participants rated current communication efficacy (1--5) and responded to an open-ended question: \emph{"If you could change anything about how AI tools communicate limits, what would it be?"}

 \smallskip
\noindent\textbf{Qualitative Analysis.} Participants were recruited on Prolific in two batches. Sign-ups from the first posting slowed over time, so we published a second posting to boost recruitment, with the same eligibility criteria and study description. We analyzed the first batch ($n=653$), as it already yielded a large corpus. To assess potential selection bias, since the first batch was determined by recruitment order rather than random or purposive sampling, we compared the two batches on demographics and survey's main measures (AI use, access tier, usage limit exposure, rated limit communication, and adaptation strategies). None differed significantly (all $p > .05$), providing no evidence that the coded subset differs from the full survey sample on these measures. 

Thematic analysis started with the first author developing an initial codebook using a subset ($n=50$) of responses. Two other coders were trained on the definitions and applied the codebook; code boundaries were refined through discussion. To account for multi-codes, inter-coder agreement was evaluated using pooled Jaccard similarity alongside Krippendorff's $\alpha$ with MASI distance~\cite{passonneau_measuring_2006}. For the response item on respondents' desired communication improvements, agreement reached $0.86$ for pooled Jaccard similarity and $0.88$ for Krippendorff's $\alpha$. All coding discrepancies were subsequently resolved through first-author adjudication, yielding $471$ substantive responses after exclusions. Themes and representative quotes are integrated in the sections below.

\subsection{Results}
\label{sec:survey-results}
    
    \paragraph{\textbf{Usage limits are commonly experienced by regular AI users, and personal-plan users are the most exposed.}}
    Among participants, 94\% had encountered at least one usage limit. Hard stops (being locked out until quota reset) were most frequent (79\%), followed by file upload limits (77\%), media generation limits (69\%), context degradation (64\%), conversation length limits (51\%), and unnotified model switches (43\%).
    
    Exposure to usage limits varied significantly by AI access tier. Workplace-provisioned users encountered hard stops significantly less often (56\%) than personally paid-subscription (83\%) or free-tier users (80\%) ($\chi^2(2)=36.65, p<.001, V=.20$).

    \paragraph{\textbf{Users cope reactively more than proactively.}}
    
    Self-reported frequency (1--5 scale) differed significantly across the three adaptation phases. Recovery (strategies enacted after a limit disrupts work) was rated most frequent ($M=3.40, SD=0.80$), followed by anticipation (planning ahead of a limit; $M=3.08, SD=0.90$), and regulation (adjusting behavior in response to a limit while working; $M=2.84, SD=0.83$), with all pairwise differences between groups significant ($F(2,1780)=243.23, p<.001$).
    
     The two most-used strategies were recovery behaviors: \emph{Context Summarization} to migrate state into a fresh session ($M = 3.49, SD = 1.02$) and \emph{Tool Switching} after hitting a limit ($M = 3.43, SD = 1.12$), each practiced at least \emph{sometimes} by 84\% and 82\% of respondents. Conversely, in-task regulation strategies were least used: \emph{Checking Limits First} ($M = 2.62, SD = 1.15$) and \emph{Model Downgrading} ($M = 2.53, SD = 1.19$) were practiced at least sometimes by only 54\% and 50\% of participants, respectively.

    \paragraph{\textbf{Unpredictable usage limits negatively impact work effectiveness and experience.}}
    
    When describing past limit encounters, 81\% of participants experienced workflow delays, most often the cost of rebuilding lost context. P22 recalled having to \emph{``start a new conversation and re-explain the context, which slowed me down and broke my flow''}. A further 27\% reported degraded output quality, and 20\% switched to an alternative platform mid-task. Ill-timed interruptions proved even more disruptive according to P597: \emph{``I could be in the middle of a groundbreaking discovery and it's only after the fact when it runs out that I would find out.''}
    
    The cognitive and affective cost was notable: 52\% reported frustration and 43\% elevated stress, with further accounts of broken concentration and mental fatigue. The recurring theme was being caught unprepared: \emph{``it always felt sudden''} (P86) and \emph{``[a limit] catches me off guard and ruins my rhythm''} (P347).
    
    \paragraph{\textbf{Workers want proactive information, before or during a task.}}
    Participants indicated that information on usage limit is most useful before starting a task (66\%) and during execution (58\%), rather than post-session (22\%), on-demand (14\%), or not surfaced at all (1\%). Evaluating current tool support (\emph{“Does your AI tool’s current way of communicating usage limits support your work?”}), participants reported a relatively centered mean ($M = 2.94, SD = 1.12$), revealing opportunities for more proactive, workflow-aligned designs. Qualitative feedback (Table~\ref{tab:q7d}) confirms that workers seek both greater visibility and actionable awareness of AI resource constraints.

    \begin{table}[h]
    \small
    \renewcommand{\arraystretch}{1.35}
    \caption{Requested changes to how AI tools communicate usage limits ($n=471$ substantive responses; multi-coded).}
    \label{tab:q7d}
    \begin{tabular}{@{}p{0.25\columnwidth}rp{0.55\columnwidth}@{}}
    \toprule
    \textbf{Code} & \textbf{\%} & \textbf{Example} \\
    \midrule
    Usage Status Bar & 41.0\% & \emph{"a persistent, easy-to-see indicator of remaining usage"} \\
    Impending Limit \newline Notification & 37.2\% & \emph{"clear reminders about how much I have left before hitting the limit"} \\
    No change & 14.4\% & \emph{"It doesn't bother me at this time. I have plenty of usage to work with"} \\
    Prompt Usage Estimate & 8.9\% & \emph{"inform us of how many tokens a prompt may use up front"} \\
    Remove Limits & 5.3\% & \emph{"I would remove the limits altogether and tiers"} \\
    Optimization Guidance & 3.0\% & \emph{"tell me how to use my usage more effectively and give tips based on how I work"} \\
    Reset Timer & 1.5\% & \emph{"a clear estimate of when access will reset"} \\
    \bottomrule
    \end{tabular}
    \end{table}

 \subsection{Discussion and Design Challenges}
\label{sec:design-challenges}

Survey findings show that participants experienced usage limits as sudden interruptions that delayed work and caused frustration and stress. Participants also responded reactively more often than proactively. These findings rely on retrospective self-reports, which may be subject to recall bias, and capture reported experience rather than observed interaction patterns. From these findings and prior work, we derive four design challenges for resource-visible AI tools, which inform the system in Section~\ref{sec:system}.

\vspace{-0.3em}
\paragraph{\textbf{Challenge 1: Lack of pre-emptive resource visibility forces high-cost recovery.}}
Participant feedback highlights a challenge centered not merely on system opacity, but on a lack of \emph{actionable visibility}. The majority of survey participants indicated that information about usage limits is most useful \emph{before starting a task} (66\%, to support planning; Section~\ref{sec:survey-results}) and \emph{during execution} (58\%, to support dynamic adjustment). Yet, participants reported adjusting their behavior during a task (in-task regulation) least often of the three adaptation phases ($M=2.84$ on a 1--5 scale). One explanation is limited situation awareness~\cite{endsley_toward_1995}, i.e., users cannot readily judge how much capacity remains relative to what a task requires. Participants described learning of limits only after the fact (\emph{``It only notified me when I reached the daily limit and it was too late''}---P67). Without this information, recovery after disruption ($M=3.40$) may be the only option left, at the cost of workflow delays (reported in 81\% of coded incident descriptions). An improved interface could therefore make continuously perceptible, visible, and actionable resource states available prior to and during task execution. An alternative is impending-limit notifications, the second most requested change (37.2\%, Table~\ref{tab:q7d}). They already exist in some commercial tools~\cite{bhowmick_every_2026}, yet some participants found them too late (\emph{``it only warned me when i used about 70 percent of it already''}---P197).

\vspace{-0.3em}
\paragraph{\textbf{Challenge 2: Displacement of AI usage information widens the evaluation gap and fragments workflow.}}

Participants reported interaction friction due to the spatial isolation of AI usage information from the primary chat interface. P140 had to keep \emph{``another tab open with the\ldots usage tracker, and that is really annoying''}, while P417 described having to navigate multi-tier submenus (\emph{``go three or four clicks deep to see usage''}). Placing usage metrics outside the workspace widens the \emph{Gulf of Evaluation}~\cite{hutchins_direct_1985}, i.e., the effort required to perceive, interpret, and evaluate a system's state against one's goals. Consistent with this, the most requested change was a persistent usage status indicator (41\%, Table~\ref{tab:q7d}), and similar requests appear in public forums for commercial tools (e.g.,~\cite{aldrich_persistent_2026,simon_usage_2026}). Embedding resource indicators directly within the message composer and model selector, where users write prompts and choose models, can support in-task calibration. An alternative is on-demand access, where usage stays outside the composer, either on a separate page (e.g., Settings > Usage in Claude~\cite{anthropic_usage_2026}) or behind a lighter interaction such as a hover or shortcut. This lowers the cost of checking but leaves users to initiate every check, and only 14\% of participants wanted limit information \emph{on demand only}.

\vspace{-0.3em}
\paragraph{\textbf{Challenge 3: Unpredictable limit enforcement causes task disruption and uncertainty.}}
Constraints often manifest as sudden mid-task failures (\emph{``the limit hit at a critical moment and threw off my whole workflow''}---P375). Unexpected task interruptions carry high cognitive costs~\cite{altmann_memory_2002} and create stress (reported by 43\% of participants), leaving users unable to judge whether an AI tool can support their task from start to finish (\emph{``I am never sure if I will be able to complete it''}---P248). Enabling users to track capacity depletion (the most requested change, 41\%, Table~\ref{tab:q7d}) and preview the cost of a message before sending it could reduce surprise. A pre-send estimate is a form of feedforward~\cite{vermeulen_crossing_2013}, showing an action's cost before users commit to it. It also supports users in projecting future status, which is a cognitively taxing aspect of situation awareness~\cite{endsley_toward_1995}. Together, remaining capacity and expected cost let users judge whether a task fits their budget. An alternative, softening enforcement by degrading gracefully (e.g., to a cheaper model) instead of stopping, would avoid the hard stop but risk silent downgrades (Challenge 4).

\vspace{-0.3em}
\paragraph{\textbf{Challenge 4: Silent model downgrades erode agency and trigger distrust.}}
Unnotified model switches were reported by 43\% of participants (\emph{``I've sometimes been switched without knowing''}---P263; \emph{``I have to ask it which model it is and it's always a different one than what I selected and what the interface shows I have selected''}---P481). When users are not notified of a model switch, they cannot tell why output quality changes and may lose confidence in the tool. To preserve agency, interfaces could transparently expose capability-cost trade-offs and retain human-in-the-loop control over model selection. An alternative is to route each message to a model automatically~\cite{ong_routellm_2025}. Even when disclosed, this takes model choice away from users. We therefore favor recommendations that are disclosed and can be overridden.

\section{System}
\label{sec:system}

    \begin{figure*}[htbp]
    \centering
    \includegraphics[width=\textwidth]{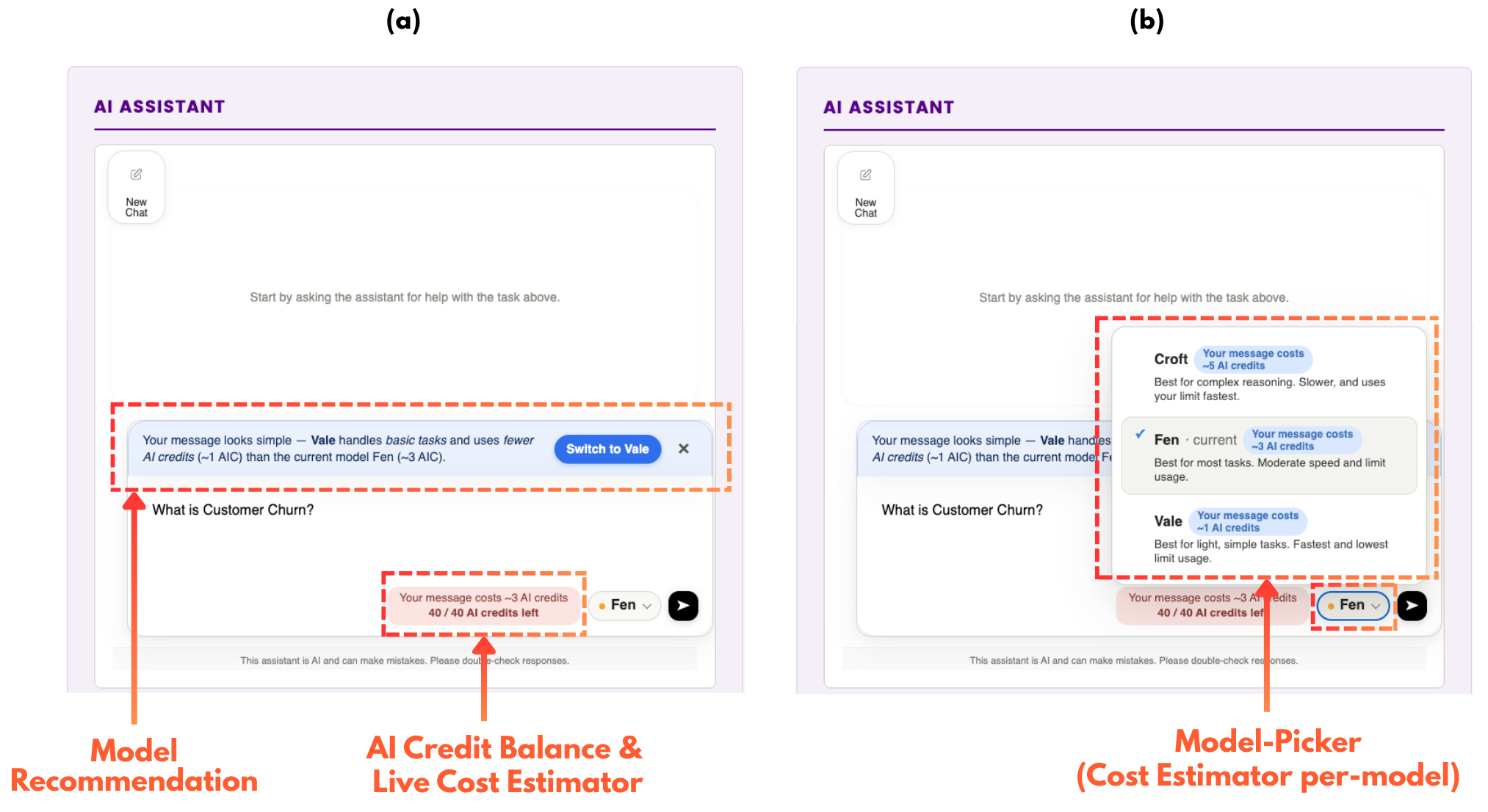}
    \caption{The system in use. (a) As the user types, a live estimate of message cost appears beside the composer with the running AI credit balance. The recommendation names both models and costs, states its reasoning, and offers a one-tap switch alongside a dismiss option. Here, the classifier identifies a basic draft while a higher-cost model (Fen) is active, recommending a switch to a lower-cost model that still meets the message's needs. (b) Opening the model picker surfaces per-model estimates for the message draft, making capability--cost trade-offs visible at choice time: the same draft costs approximately 1, 3, or 5 credits depending on model.}
    \Description{Two screenshots of the same AI Assistant chat panel, labeled (a) and (b), each with a purple header, message log, and composer bar with a model selector. (a) shows the recommendation bar and credit estimate, annotated with arrows labeled "Model Recommendation" and "AI Credit Balance \& Live Cost Estimator." (b) shows the open model picker, annotated with an arrow labeled "Model-Picker (Cost Estimator per-model)."}
        \label{fig:system-walkthrough}
    \vspace{-1em}
\end{figure*}

To evaluate how interfaces can systematically address Challenges 1--4, we developed a prototype chat system (Fig.~\ref{fig:system-walkthrough}) as a concrete design instantiation. Rather than exposing raw token counts or monetary costs, which vary across model architectures and add cognitive overhead, we operationalized these insights into an AI-credit system, using our interface as a research probe to test real-time feedforward and model guidance.

Our interface addresses these design challenges through four core mechanisms:
    \begin{itemize}[leftmargin=*, topsep=2pt, itemsep=2pt]
        \item \textbf{In-Situ Credit Visibility (Challenges 1 and 2):} A running credit balance beside the composer keeps remaining capacity continuously visible during interaction.
        \item \textbf{Pre-Send Cost Estimation (Challenges 2 and 3):} As users draft a prompt, a live estimator projects resource consumption prior to sending, rendering variable expenses predictable.
        \item \textbf{Per-Model Cost Comparison (Challenges 2 and 4):} The model selector displays real-time cost estimates across available models (e.g., 1, 3, or 5 credits), exposing capability-cost trade-offs at choice time.
        \item \textbf{Transparent Model Guidance (Challenge 4):} Instead of silent tier downgrades, the interface recommends cost-effective models with explicit rationale while preserving human-in-the-loop overrides.
    \end{itemize}

\subsection{Models and AI Credits}

    The system offers three models via a selector in the composer (Fig.~\ref{fig:system-walkthrough}b). Ordered by capability and cost, the models are labeled \textbf{Vale} (Claude Haiku 4.5), \textbf{Fen} (Claude Sonnet 4.6; default), and \textbf{Croft} (Claude Opus 4.8). Each tier features concise guidance:
    
    \begin{itemize}[nosep]
        \item \textbf{Vale:} \emph{``Best for light, simple tasks; fastest and lowest limit usage.''}
        \item \textbf{Fen:} \emph{``Best for most tasks; moderate speed and limit usage.''}
        \item \textbf{Croft:} \emph{``Best for complex reasoning; slower, and uses limit fastest.''}
    \end{itemize}

    Prior work reports that the same request can produce responses of different lengths, making exact reply-length prediction uncertain~\cite{zheng_response_2023}. Adapting their length-binning approach to buffer prediction errors, we adopt three coarse categories: short, medium, and long. AIC then maps the predicted length category and selected model to a per-exchange charge:
    \begin{equation}
        \label{eq:aic}
        \text{AIC}_{\text{spent}}(e, m) = B_{\ell(e)} \cdot k_m
    \end{equation}

    where $\ell(e) \in \{\text{short}, \text{medium}, \text{long}\}$ is the predicted length category of exchange $e$'s reply, $B_{\ell(e)} \in \{1, 2, 3\}$ is that category's base cost, and $k_m$ is the model multiplier ($1$ for Vale, $3$ for Fen, and $5$ for Croft), preserving the $1{:}3{:}5$ cost ratio of commercial APIs. Actual provider costs can also depend on accumulated conversation history and caching. We omit these history-dependent adjustments to make expenditure easier for users to anticipate and track. Overall, scoring retains the progression central to our study: costs scale with response-length category and model choice, and each exchange draws from a shared, finite budget.
    
    Task complexity is evaluated separately (Section~\ref{sec:modelrecommendationengine}) to guide model recommendations without altering this cost calculation. Reasoning settings for each model were left at their API default, isolating user decision-making around model \emph{choice} rather than model \emph{configuration}. To operationalize capacity constraints, the interface tracks expenditure against a configurable budget (defaulting to 40 AI credits). Upon budget exhaustion, the interface displays a lockout message (\emph{``You're out of AI credits. Wait for 2 minutes until your plan usage resets.''}) and disables the composer for two minutes before credits automatically reset.

\begin{figure*}[h]
        \centering
        \includegraphics[width=0.9\linewidth]{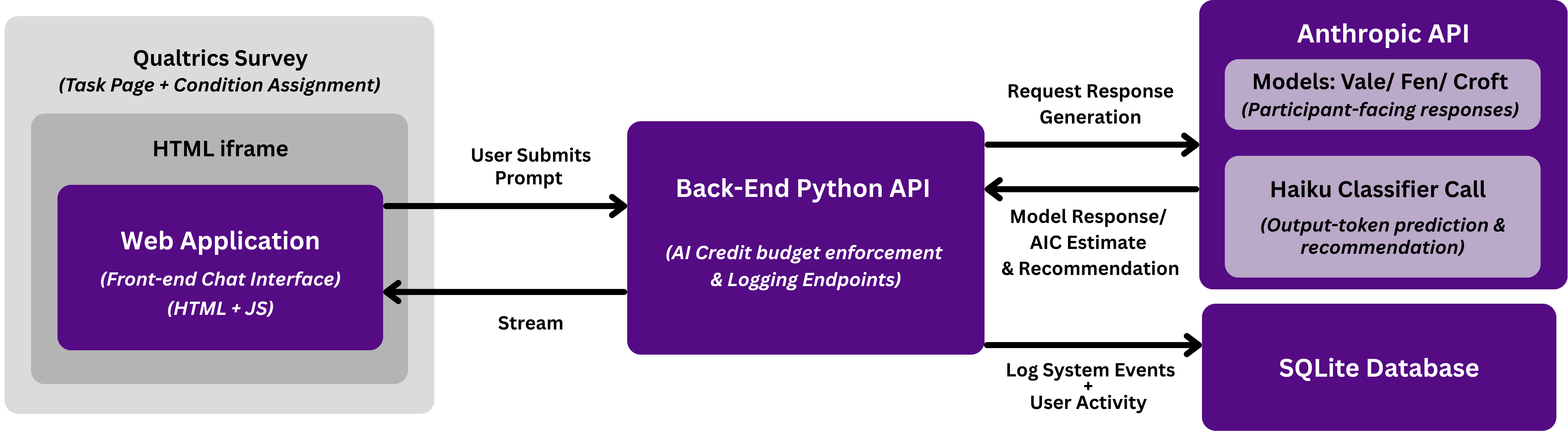}
        \caption{System architecture. The participant-facing chat frontend is embedded via iframe in Qualtrics. A FastAPI backend records credit expenditure and routes requests to the Anthropic API: model responses use the user-selected tier (Vale, Fen, or Croft), while a concurrent Haiku classifier computes live cost estimates and recommendation nudges. Interaction logs are recorded server-side in a SQLite database.}
        \Description{Architecture diagram with four boxes and directional arrows. The Qualtrics Survey box contains an HTML iframe box, which contains the Web Application (front-end chat interface) box. The Web Application connects bidirectionally to the Back-End Python API: an arrow labeled "User Submits Prompt" points from Web Application to Back-End API, and an arrow labeled "Stream" points back from Back-End API to Web Application. The Back-End Python API connects bidirectionally to the Anthropic API box: an arrow labeled "Request Response Generation" points to Anthropic API, and an arrow labeled "Model Response / AIC Estimate \& Recommendation" points back. The Anthropic API box contains two sub-boxes, Models (Vale/Fen/Croft) and Haiku Classifier Call. A one-way arrow labeled "Log System Events + User Activity" points from the Back-End Python API to the SQLite Database box.}
        \label{fig:SystemArchitecture}
        \end{figure*}

\vspace{-1em}
\subsection{Live Cost Estimator}
\label{sec:livecostestimator}

The interface surfaces resource information at three critical decision points:
\begin{enumerate}[leftmargin=*, topsep=2pt, itemsep=2pt]
    \item \textbf{Persistent Balance:} A running credit balance sits beside the composer, showing remaining task budget independent of active drafting.
    \item \textbf{Pre-Send Estimate:} As a user types, a live estimate displays projected message cost (\emph{``Your message costs $\approx N$ AI credits''}) alongside remaining quota (\emph{``X / 40 AI credits left''}), updating dynamically to enable composition-time planning (see Fig.~\ref{fig:system-walkthrough}a). 
    \item \textbf{Per-Model Breakdown:} Opening the model picker displays this live cost calculated across all three tiers, clarifying relative expenditure prior to selection.
\end{enumerate}

\vspace{-0.5em}
\paragraph{Computation.} Following a pilot-calibrated 700\,ms debounce pause, the draft and conversation history are evaluated by a background Haiku classifier to predict reply length. Equation~\eqref{eq:aic} then calculates the projected credit cost. A sequence guard discards out-of-order classifier responses so that stale estimates cannot overwrite current ones. The estimated credit cost displayed at the moment of submission is the amount deducted from the user's AI credit balance.

\subsection{Model Recommendation Engine}
\label{sec:modelrecommendationengine}

To guide user decision-making, a recommendation engine evaluates reasoning complexity and dynamically suggests suitable models as users draft their message. Rather than silently dispatching queries as automated routers do~\cite{ong_routellm_2025}, our system advises and discloses its rationale, preserving user control over model selection (Challenge 4). 

When the active model mismatches task demands, the interface displays an actionable nudge (e.g., \emph{``Your message looks moderately complex --- Fen offers stronger reasoning but uses more AI credits ($\sim$6 AIC) than Vale ($\sim$2 AIC).''}). Users can accept the proposal via a single-click \emph{Switch to [model]} button or dismiss it. If dismissed, the nudge clears without changing models and will not resurface for that draft. When the active model already matches task complexity, a non-actionable status message confirms the fit (e.g., \emph{``The current Fen model is a good fit for your message ($\sim$6 AI credits).''}). All actionable recommendations are bi-directional: while the system suggests lightweight models for simpler drafts, it also recommends heavier reasoning models (e.g., Vale to Fen) when a draft demands higher-tier reasoning. The engine is a decision aid rather than an optimizer. It presents each option's cost and fit but leaves the model choice to the user.

\vspace{-0.5em}
\paragraph{Computation.} A background classifier (system prompt in Appendix~\ref{appendix:classifier}) evaluates how much reasoning a draft demands and recommends the corresponding model tier. The same classifier call also returns the cost estimate and runs after each pause in typing (Section~\ref{sec:livecostestimator}), so the recommendation is re-evaluated as the draft grows, and the suggested model can differ across the drafting of a single message. Output length and reasoning complexity are treated as orthogonal dimensions: a concise reply may demand heavy reasoning, whereas an extended response may remain mechanical. Both length-prediction and model-recommendation pipelines were validated against synthetic benchmark requests prior to deployment (Appendix~\ref{appendix:classifier-validation}).

\subsection{System Architecture}

The system couples a FastAPI backend hosted on Render\footnote{\url{https://render.com}} with a JavaScript chat frontend embedded via iframe in Qualtrics. Qualtrics initializes the session with participant IDs, condition parameters, and task prompts. An append-only SQLite database logs all interaction events, credit expenditures, model selections, and recommendation acceptances or dismissals. Fig.~\ref{fig:SystemArchitecture} illustrates the end-to-end data flow across these components.

\subsection{Piloting and Calibration}
\label{sec:piloting}

Iterative piloting ($n=32$ across four pilot studies) calibrated key system parameters using interaction logs and participant feedback. Refinements spanned recommendation phrasing, UI components and the classifier system prompt. Piloting also informed parameters, e.g., establishing the 40-credit task budget and the 700\,ms debounce threshold to balance estimation responsiveness against background API overhead. Log analyses also guided system decisions; for instance, consolidating an initial two-call pipeline into a single background Haiku call reduced latency in live estimates.
\section{Experiment: Effects of Resource Visibility and Model Recommendation}
\label{sec:Experiment}

    \begin{figure*}[htbp]
    \centering
    \includegraphics[width=\textwidth, trim=0 7pt 0 3pt, clip]{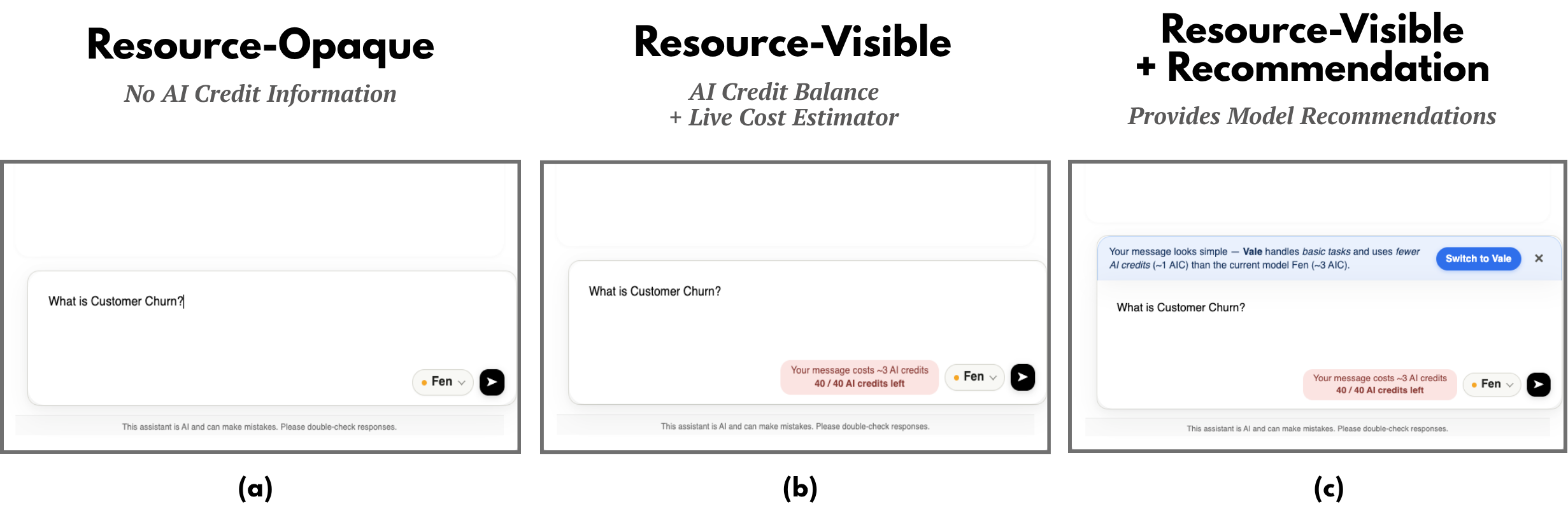}
    \caption{The three interface conditions. (a) \textsc{Resource-Opaque} shows no AI usage information. (b) \textsc{Resource-Visible} additionally displays a persistent AI credit balance and a live per-message cost estimate based on message draft. (c) \textsc{Resource-Visible + Recommendation} surfaces a text-based model recommendation, judged by a real-time complexity classifier, either proposing a model switch or, when the active model already fits the task, confirming that fit with no action to take.}
    \Description{Three labeled chat composer panels showing the same typed message, "What is Customer Churn?", above a composer bar with a model selector reading "Fen" and a send button. (a) Resource-Opaque, labeled "No AI Credit Information," shows no additional information. (b) Resource-Visible, labeled "AI Credit Balance + Live Cost Estimator," adds a pink badge above the selector reading the message cost and remaining credit balance. (c) Resource-Visible + Recommendation, labeled "Provides Model Recommendations," adds the same badge plus a blue recommendation banner above the message with a "Switch to Vale" button and a dismiss (X) button.}
        \label{fig:3conditions}
    \vspace{-1em}
\end{figure*}

Grounded in survey findings ($N=953$) showing that users adapt reactively to usage limits but ask for clearer usage information, this experiment evaluates how our proof-of-concept system (Section~\ref{sec:system})—featuring real-time credit tracking and model recommendations—impacts user behavior and experience under limits. Two research questions are addressed:

\begin{description}[font=\normalfont\bfseries, leftmargin=*, topsep=2pt, itemsep=2pt]
    \item[RQ2] How does making AI resource state visible affect users' resource expenditure, prompting strategies, and cognitive and affective experiences under usage limits?
    \item[RQ3] How do users respond to layered model recommendations in their model-switching behavior, sense of control, and trust in the suggestion?
\end{description}

\subsection{Study Design}
\label{Study-design}
    
This evaluation was operationalized across three conditions of increasing intervention (interfaces shown in Fig. \ref{fig:system-walkthrough} \& \ref{fig:3conditions}):
\begin{itemize}[leftmargin=*, topsep=2pt, itemsep=2pt]
    \item \textbf{\textsc{Resource-Opaque}:} no AI-credit information appeared in the interface, and the usage limit surfaced only once it was reached, at which point all models became unavailable for a 2-min lockout (used across conditions).
    \item \textbf{\textsc{Resource-Visible}:} an AI-credit balance was shown continuously in the composer, a per-model cost estimate appeared in the model picker, and a live estimate of the current message's cost appeared before sending (Section~\ref{sec:livecostestimator}). 
    \item \textbf{\textsc{Resource-Visible + Recommendation}:} everything present in \textsc{Resource-Visible} remained, and the interface additionally surfaced a dismissible model recommendation nudge as each message was drafted (Section~\ref{sec:modelrecommendationengine}).
\end{itemize}
        
We used a \emph{within-subjects design}, fully counterbalancing experimental condition, task, and presentation order across participants using a Graeco-Latin square.

\subsection{Tasks}
\label{sec:tasks}

\paragraph{Task Selection and Rationale.} Participants completed three open-ended writing tasks using their assigned interface condition. Each task simulated a workplace scenario; see Appendix~\ref{appendix:study2-tasks}:
\begin{enumerate}[leftmargin=*, topsep=2pt, itemsep=2pt]
    \item \textbf{Contractor Dispute:} Resolve a stalled office renovation involving missed inspections, water damage, and an unresponsive contractor.
    \item \textbf{Sales Training:} Build a sales training plan for a ten-person team under strict budget and timeline constraints.
    \item \textbf{Customer Churn:} Diagnose six months of accelerating subscription cancellations using exit-survey data.
\end{enumerate}

Grounded in recent human–generative AI task paradigms \cite{wu_human-generative_2025} and O*NET work activity classifications \cite{chatterji_how_2025}, tasks were operationalized using Campbell's task complexity framework \cite{campbell_task_1988}. We prioritized \emph{judgmental complexity} (evaluating conflicting trade-offs) over \emph{information volume} (processing dense context) to prevent single ``front-loaded'' prompting. Task scenarios required dual-phase written deliverables: a diagnostic assessment followed by an execution artifact. 

While our task design aimed to balance workflow realism in an experimental setting, it carries inherent limitations. Specifically, tasks rely on static contextual inputs rather than fully dynamic, interactive environments, and operate within single-session bounds rather than extended project cycles. Constructing experimental tasks that capture real-world human-AI decision-making remains a known methodological bottleneck in Human-AI Interaction \cite{raees_people_2026, salimzadeh_missing_2023} (see Section~\ref{sec:limitations-future-work}).

\paragraph{Experiment controls.} Input drafts were capped at 250 characters, instruction copying was disabled to prevent wholesale prompt pasting (following ~\cite{tan_impact_2026}), and full-screen mode was enforced during tasks. Additionally, each task began with a resetting allocation of 40 AI credits, where credit depletion triggered an automatic 2-minute lockout before access of the AI tool resumed. Calibrated through iterative piloting (Section~\ref{sec:piloting}), this rate-limiting mechanic simulated realistic usage quotas without preventing task completion. Participants were briefed on these mechanics and tested via comprehension checks (Section~\ref{sec:Procedure}).

\subsection{Participants}
\label{Participants-Experiment}

We recruited participants via Prolific from the pool of prior survey respondents who opted into follow-up research (Section~\ref{sec:survey recruitment}). After excluding responses that failed attention, authenticity, or quality checks, the final sample comprised $N = 135$ participants ($405$ total task-instances). Post-exclusion, the nine counterbalancing branches (Section~\ref{Study-design}) ranged from n=12 to 19 participants; a sensitivity analysis confirmed this imbalance introduced no task-content or serial-position confounds. 

To attribute quotes and open-ended responses, experiment participants are identified as EP1–EP135, numbered separately from survey participants (P1–P953). The study protocol was approved by our institutional review board (IRB). Compensation was \$12.00 for completing the study (median completion time: 1h 5m 18s).

\vspace{-0.5em}
\paragraph{\textbf{Prior AI Use.}}
Experiment participants were drawn from the survey sample (Section~\ref{sec:survey recruitment}); all were regular users with at least 5 hours of weekly AI tool use (survey eligibility). Appendix~\ref{appendix:study2-participants} shows experiment participants' weekly AI use, exposure to AI usage limits, and access tier, and that they closely matched the full survey sample. Nearly all participants (99.2\%) who had encountered a usage limit reported using one or more resource-management strategies at least \emph{sometimes}, indicating prior experience with these practices. The survey did not, however, collect AI expertise, so its influence on the results cannot be assessed (Section~\ref{sec:limitations-future-work}).

\subsection{Procedure}
\label{sec:Procedure}
Participants were recruited online via Prolific and entered the Qualtrics survey. They were required to use a desktop or laptop device and complete the study in one sitting.

\begin{enumerate}
    \item \textbf{Consent \& Onboarding.} After providing consent, participants reviewed instructions and completed a 4-item comprehension check to ensure they understood the instructions.
    \item \textbf{Task and Survey.} Participants completed three tasks, each followed by a post-task survey (Section~\ref{sec:measures}).
    \item \textbf{Interface Ranking.} Upon completion of tasks, participants were asked whether they had noticed interface differences across tasks. They were then shown descriptions and screenshots of the conditions and provided ranking from most to least preferred, with an open-ended rationale.
    \item \textbf{Debriefing.} Participants were debriefed and offered the option to withdraw their data without penalty.
\end{enumerate}

\subsection{Measures}
\label{sec:measures}

We evaluated outcomes across four categories: (1)~model selection and resource expenditure, (2)~cognitive and affective experience, (3)~prompting strategy, and (4)~qualitative feedback and preferences.
        
    \paragraph{\textbf{Model Selection and Resource Expenditure}}
    Measures here were captured via system logs, computed per task:
    \begin{itemize}
        \item \textit{Model switches}: number of changes between consecutive model choices, including returns to a previously selected model.
        \item \textit{Distinct models used}: number of \emph{unique} models selected during a task (of the 3 available).
        \item \textit{Model-picker opens}: instances where a participant clicked model-picker to view available models and credit estimates, independent of whether they actually switched models.

       \item \textit{Resource expenditure}: \textit{total AI credits spent} and \textit{limit-hit incidence} (reaching 0 credits and triggering the 2-minute lockout). The two can diverge (e.g., spending 39 of 40 credits involves 0 limit hits, whereas spending 90 credits involves 2 limit hits: two full budgets, then 10 more credits after the second lockout). Importantly, resource expenditure describes how participants used the budget and how often they reached its limit, not task efficiency or output quality.
       
        \item \textit{Recommendation adoption (in the \textsc{Resource-Visible + Recommendation} condition only)}: adoption of the model recommendations was measured in two ways. First, what participants did with each recommendation nudge (i.e., the dismissible banner that explained its recommended model and offered a one-click switch to it): \textit{accept} it (switching to the recommended model through the nudge), \textit{dismiss} it (manually closing the nudge), or \textit{ignore} it (taking no explicit action). Second, whether participants' subsequent model selections matched the recommended model, since participants could also select it manually in the model picker instead of accepting it through the nudge. Thus, for each prompt sent, we compared the model used with the \emph{last model recommended} to the participant, to see whether it was \textit{aligned} with the recommendation.
    \end{itemize}

\paragraph{\textbf{Cognitive and Affective Experience}}
Post-task surveys evaluated experience using a 7-point scale ($1=\text{Strongly Disagree}$, $7=\text{Strongly Agree}$):

\begin{itemize}
    \item \textit{Token anxiety: ``I felt anxious about my AI usage limits while working on this task.''} Grounded in Mullainathan and Shafir's bandwidth tax~\cite{mullainathan_scarcity_2013} rather than general technology or AI anxiety constructs~\cite{wang_development_2022}, this measures the psychological cost of resource visibility: if scarcity captures attention as bandwidth-tax theory predicts, displaying AI credit balance may induce anxiety.
    
    \item \textit{Perceived control: ``I felt in control of how I worked with the AI on this task.''} Adapted from sense-of-control measures used in human-AI task collaboration research~\cite{wu_human-generative_2025}, this tests a competing possibility to token anxiety: visibility and a recommendation could support agency.
    
   \item \textit{Trust: ``I trusted the AI's recommendation about which model to use.''} Adapted from Körber~\cite{korber_theoretical_2019}, this assesses whether the explainable recommendation earns trust. Unlike prior work focused on algorithm aversion after errors~\cite{dietvorst_algorithm_2015} or appreciation in error-free settings~\cite{logg_algorithm_2019}, this isolates trust in real-time model suggestions.
    
    \item \textit{Cognitive workload}: Measured using NASA-TLX~\cite{hart_development_1988} across six subscales (Mental Demand, Physical Demand, Temporal Demand, Performance, Effort, and Frustration; 0--100 continuous sliders).
\end{itemize}

\paragraph{\textbf{Prompting Strategy}}
To evaluate whether resource constraints and system guidance impact how participants structure their interactions, the survey included the following self-report items:
\begin{itemize}
    \item \textit{Decomposition: ``When you sent messages to the AI, how much did you typically ask for in a single message?''} (\textit{a small, specific action or question each time}; \textit{a few related things bundled together}; \textit{a large or full chunk of the task all at once}). This assesses whether resource visibility encourages participants to consolidate interactions into larger per-message payloads to conserve credits.

    \item \textit{Planning: ``Which of the following best describes your approach to planning your messages for this task?''} (\textit{I didn't plan ahead, I broke the task into messages as I went, based on the AI's answers}; \textit{I planned how to break the task down before I started using the AI}; \textit{I asked the AI to plan the breakdown, then followed that}; \textit{something else}). This assesses whether budget visibility fosters upfront human planning or shifts delegation onto the system.

    \item \textit{Verification: ``In this task, did you ever ask the AI to confirm, double-check, or explain its answer before you used it?''} (\textit{No}/\textit{Yes}). This measures willingness to expend credits on quality-assurance when resource costs are salient.
\end{itemize}

Self-reports capture aspects of prompting that logs cannot, such as planning before typing, but they rely on participants' awareness and recall of their own behavior. We therefore complemented them with log-based measures, computed per task: (1) the number of prompts sent; (2) mean prompt length, (3) first-prompt length, and (4) total prompt length, all in characters; and, for tasks with at least two prompts, (5) the mean absolute change in length and (6) the word overlap (Jaccard similarity) between consecutive prompts. Because drafts were capped at 250 characters, per-prompt length varies only within that range, whereas the number of prompts per task is not experimentally bounded.

\vspace{-4pt}
    \paragraph{\textbf{Model-Choice Explanations and Interface Preference (Open-Ended \& Ranked Response)}}
    Participants explained their model choice and switching rationale, providing qualitative context on decision-making (e.g., whether switches were driven by curiosity or system recommendations). At the study's end, participants also ranked the three interface conditions from most to least preferred, then explained their ranking in an open-ended response.
\section{Experiment Results}
\label{sec:results}

All models are fit over $N=135$ participants (405 task-instances), with a random intercept for participant. Continuous measures use linear mixed models; binary and count measures use generalized mixed models (binomial and Poisson, or negative binomial where overdispersed). Pairwise contrasts are Holm-corrected. We also re-fit every continuous model with task added as a fixed-effect covariate and as a crossed random intercept; we report this check only where its result is statistically significant.

\subsection{Making resource state visible raised anxiety}
\label{sec:results-raisedanxiety}

\begin{figure*}[t]
    \centering
    \begin{subfigure}[b]{0.34\textwidth}
        \centering
        \includegraphics[width=\linewidth]{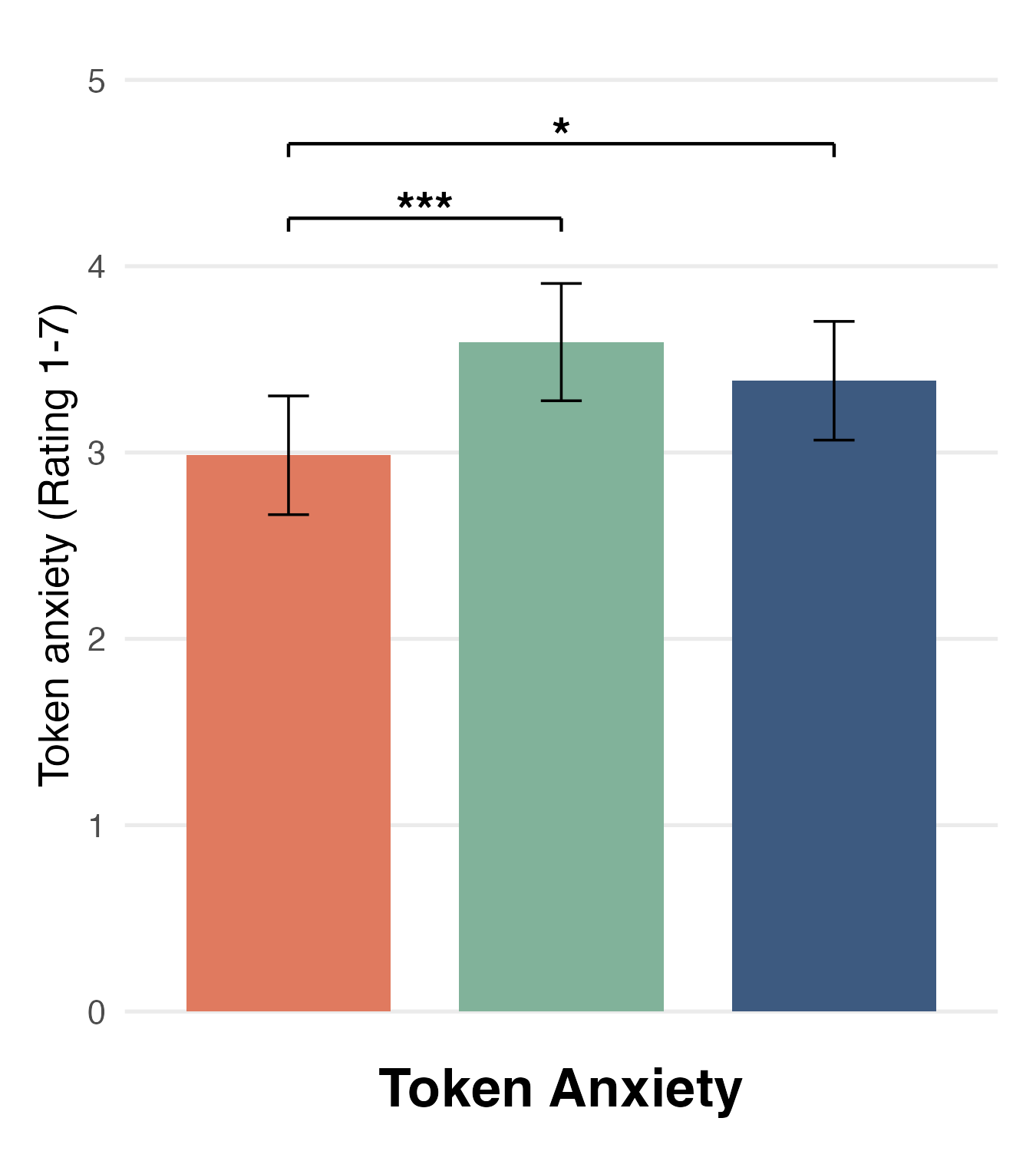}
    \end{subfigure}
    \hfill
    \begin{subfigure}[b]{0.63\textwidth}
        \centering
        \includegraphics[width=\linewidth]{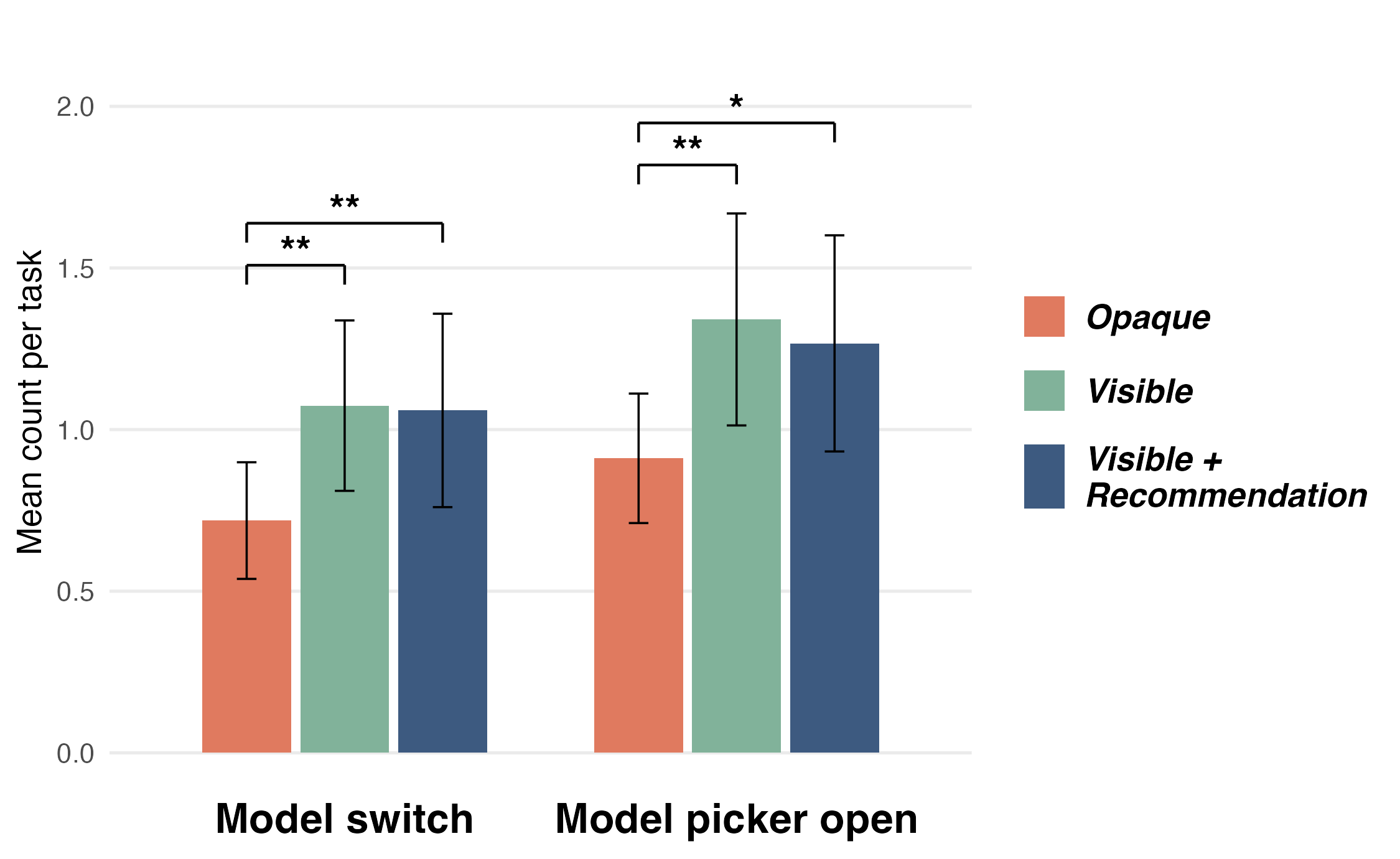}
    \end{subfigure}
    \caption{Left to right: Mean token anxiety rating by interface condition, mean model switch count and model-picker-open counts per task. Token anxiety and both behavioral measures were significantly higher for \textsc{Resource-Visible} and \textsc{Resource-Visible + Recommendation} than \textsc{Resource-Opaque}. Error bars show 95\% CIs. Holm-corrected significance: * $p<.05$, ** $p<.01$, *** $p<.001$.}
    \Description{Two grouped bar charts side by side, each with three bars per group colored orange for Opaque, green for Visible, and dark blue for Visible + Recommendation. Left chart, Token Anxiety (rated 1-7): Opaque approximately 3.0, Visible approximately 3.6, Visible + Recommendation approximately 3.4. Right chart, Mean count per task, two groups: Model switch (Opaque approximately 0.7, Visible approximately 1.1, Visible + Recommendation approximately 1.05) and Model picker open (Opaque approximately 0.9, Visible approximately 1.35, Visible + Recommendation approximately 1.25). Significance brackets and confidence intervals are as stated in the caption.}
    \label{fig:anxiety-and-switching}
      
\end{figure*}

Shown in Fig. \ref{fig:anxiety-and-switching}, token anxiety differed significantly by condition ($F(2,268)=6.92$, $p=.001$). Participants felt significantly more anxious under \textsc{Resource-Visible} ($M=3.59$, $SD=1.87$; $b=0.61$, $SE=0.17$, $t(268)=3.66$, $p<.001$) and \textsc{Resource-Visible + Recommendation} ($M=3.39$, $SD=1.89$; $b=0.40$, $SE=0.17$, $t(268)=2.41$, $p<.05$) than under \textsc{Resource-Opaque} ($M=2.99$, $SD=1.89$). There were no pairwise differences between the two visibility conditions (\textsc{Resource-Visible + Recommendation} vs. \textsc{Resource-Visible}, $p>.05$).

\subsection{Resource state visibility increased model switching and model-picker-opens}
\label{sec:switching-picker}

Participants switched models during their tasks more often in conditions where resource state (AI credit availability) was visible. Model switches were significantly higher under \textsc{Resource-Visible} ($M=1.07$, $SD=1.56$; $IRR=1.49$, $p_{\text{holm}}<.01$) and \textsc{Resource-Visible + Recommendation} ($M=1.06$, $SD=1.77$; $IRR=1.47$, $p_{\text{holm}}<.01$) than under \textsc{Resource-Opaque} ($M=0.72$, $SD=1.07$), with no difference between the two visibility conditions ($p>.05$).

Model-picker-opens refer to clicking to view the available models and their per-model cost estimates, without necessarily switching models. This measure followed the same pattern: Participants opened the model picker significantly more under \textsc{Resource-Visible} ($M=1.34$, $SD=1.94$; $IRR=1.47$, $p_{\text{holm}}=.003$) and \textsc{Resource-Visible + Recommendation} ($M=1.27$, $SD=1.98$; $IRR=1.39$, $p_{\text{holm}}=.011$) than \textsc{Resource-Opaque} ($M=0.91$, $SD=1.19$), again with no difference between the two visibility conditions ($IRR=0.94$, $p=.594$). These two measures together suggest that visibility increased participants' engagement with model selection.

The number of different models used within a task out of the three available (i.e., distinct models used), did not differ by condition (all $p>.05$). This measure counts how many of the three models a participant tried at least once, so unlike model switches, it is unaffected by repeated switching between the same two models. The increase in model switching therefore reflects more movement within a set of options participants had already settled on, rather than broader exploration of available models.

\vspace{-7pt}
\subsection{Resource expenditure, workload, and prompting strategy showed no significant differences by visibility}

Despite the increase in model switching and exploration, we found no significant differences in resource expenditure. Total AI credits used did not differ significantly by condition ($F(2,268)=0.96$, $p=.39$), nor did limit-hit incidence ($\chi^2(2)=0.24$, $p=.89$). Likewise, none of the NASA-TLX subscales differed significantly by condition, nor did perceived control or self-reported prompting strategy (all $p>.05$). Logged prompt behavior showed the same pattern. Participants did not send significantly different numbers of prompts per task ($\chi^2(2)=1.67$, $p=.43$), nor did their prompts differ in character length ($F(2,268)=0.45$, $p=.64$). First-prompt length, total prompt length, mean absolute change in length between consecutive prompts, and word overlap between consecutive prompts also did not differ significantly by condition (all $p>.24$). Appendix~\ref{appendix:contrasts} reports effect estimates, 95\% CIs, and Holm-corrected $p$-values for every pairwise condition contrast.

Together, these results suggest that visibility raised anxiety and increased model-management activity, with no significant differences in workload, perceived control, prompting strategy, or resource expenditure.

\vspace{-7pt}
\subsection{Trust in the recommendation was high but adoption was low}
\label{sec:results-recommendation}

Within \textsc{Resource-Visible + Recommendation}, participants reported moderately high trust in the AI's recommendation about which model to use ($M=5.37$, $SD=1.56$ on a 7-point scale). This did not translate into consistent adoption.

\paragraph{Acceptance of recommendation nudge.} Among the 126 participants shown at least one actionable recommendation\footnote{The remaining 9 participants were not shown any actionable recommendation, as they happened to select models the classifier judged appropriate. When the active model already matches what the classifier would recommend, the recommender provides confirmation that the current model is a good fit, with no switch to accept or dismiss (Section~\ref{sec:modelrecommendationengine}).}, we computed each participant's response rates across the recommendations they saw and averaged these across participants. Mean acceptance of the recommendation nudge was 5.4\%, mean dismissal 0.5\%, and mean ignore 94.1\% (at the event level, of 586 actionable recommendations shown, 31 were accepted, 7 dismissed, and 548 ignored). Acceptance was concentrated in 23 participants (18.3\%), most of whom accepted only once, and all 7 dismissals came from three participants, two of whom ranked the recommendation interface least preferred and described the nudges as intrusive. Acceptance and dismissal were both rare, so participants typically proceeded without engaging with the recommendation nudge. Participants' open-ended accounts of these decisions are examined in Section~\ref{sec:agency-paradox}.

    \begin{table}[h]
    \caption{Model used for the 333 prompts for which an actionable recommendation was shown during drafting in the \textsc{Resource-Visible + Recommendation} condition. Percentages are of these 333 prompts.}
    \label{tab:alignment}
    \small
    \begin{tabular}{lrr}
    \toprule
     & Prompts & \% \\
    \midrule
    \textbf{Prompts with an actionable recommendation} & \textbf{333} & \textbf{100} \\
    \addlinespace[3pt]
    \hspace{2em}\textbf{Recommended model used (aligned)} & \textbf{45} & \textbf{13.5} \\
    \hspace{4em}\textit{via nudge acceptance} & 19 & 5.7 \\
    \hspace{4em}\textit{via model picker} & 26 & 7.8 \\
    \hspace{2em}\textbf{Another model used (not aligned)} & \textbf{288} & \textbf{86.5} \\
    \bottomrule
    \end{tabular}
    
    \end{table}

\paragraph{Alignment with the recommended model.} Participants could also follow a recommendation by selecting the recommended model manually in the model picker, which the nudge responses do not capture. Participants used the recommended model in only 13.5\% of the prompts for which an actionable recommendation appeared while drafting (45 of 333 prompts; Table~\ref{tab:alignment}). At the participant level, more participants used the recommended model at least once ($n=36$ of 126) than accepted a nudge ($n=23$). Notably, alignment cannot establish that the recommendation motivated the choice, since participants may have selected the model for other reasons (Section~\ref{sec:design-implications}).

\subsection{The recommendation was preferred despite showing no advantage on any measured outcome}

At the end of the study, participants were told that the interface had varied across tasks in how much AI-usage information it displayed and whether it offered model suggestions, and were shown descriptions and screenshots of all three versions. Asked to rank the three from most to least preferred, \textsc{Resource-Visible + Recommendation} was ranked most preferred by 68.1\% of participants ($n=92$), \textsc{Resource-Visible} was most often ranked second, by 68.9\% ($n=93$), and \textsc{Resource-Opaque} was ranked least preferred by 81.5\% ($n=110$).

This stated preference, however, is not corroborated by the study's other measures: as previously reported, \textsc{Resource-Opaque} caused significantly lower anxiety than \textsc{Resource-Visible + Recommendation} (Section~\ref{sec:results-raisedanxiety}), yet it was least preferred by the majority of participants. Nor is the preference explained by comparing the two visible conditions to each other. \textsc{Resource-Visible + Recommendation} did not differ significantly from \textsc{Resource-Visible} on affective and cognitive workload scales, prompting-strategy or resource expenditure. In fact, participants preferred the recommendation condition despite adopting the recommended model infrequently (13.5\% of prompts with an actionable recommendation). We return to this gap between stated preference and measured experience in Section~\ref{sec:discussion}.

\section{Discussion}
\label{sec:discussion}

Usage limits are a routine condition of AI-mediated work, and our survey suggests that users largely absorb them \textit{after} the fact: recovery strategies enacted once a limit has already disrupted work were reported far more often than anticipatory or in-task ones. This asymmetry motivates the design question of whether making resource state visible can shift user adaptation earlier. Experimental findings suggest that surfacing real-time credit consumption raised token anxiety and increased model exploration with no significant differences in resource expenditure, prompting strategy, or workload. Layering an explainable recommendation onto that visible state produced a second dissociation, where participants reported high trust and preferred the guided interface, but tended not to act on its suggestions.

  \vspace{-0.4em}
\subsection{The Affective Cost of Resource Visibility and Its Potential Mechanisms}
\label{sec:discussion-attentionalcost}

    Unlike established technology-anxiety measures, which concern fear of a system's complexity or reliability \cite{heinssen_assessing_1987, wang_development_2022}, \emph{token anxiety} in the context of usage-limited AI tools reflects apprehension surrounding resource exhaustion and quota depletion. While the concept has gained traction in practitioner discourse, it remains unformalized in academic literature \cite{hutchins_we_2026, morgan_token_2026}. Crucially, our findings demonstrate that token anxiety is driven by resource constraint \textit{visibility} rather than the constraint itself: participants in both \textsc{Resource-Visible} conditions reported significantly higher token anxiety than those in \textsc{Resource-Opaque}.
    
    Real-time AI credit displays, particularly where there is a limit-hit penalty (as in our case), may increase loss aversion, shifting attention from executing the task to conserving the resource. EP79 offered an account consistent with this: \emph{``I'd end up not even being able to focus on that task because I'd be too worried about the constraints.''} This shift may also reflect perceiving the resource as limited, independent of whether it is actually running low \cite{mullainathan_scarcity_2013}, and visibility may heighten awareness of remaining credits.
    
    Additionally, attentional control theory \cite{eysenck_anxiety_2007} offers a potential account of how anxiety may divert attention from the task. Anxiety shifts attentional processing from top-down, goal-directed control toward bottom-up, stimulus-driven capture, impairing the inhibitory mechanisms required to suppress goal-irrelevant cues. In other words, anxiety may make it difficult for users to ignore visual distractions, which could turn the AI credit counter into an attentional burden that pulls focus away from task execution.
    
    Cognitive Load Theory (CLT) \cite{sweller_cognitive_1988} adds a complementary explanation. The \textsc{Resource-Visible} condition displays consumption continuously, whether or not the information is needed at a given moment. While CLT was developed for instructional contexts, the core mechanism plausibly transfers: a continuously updating counter may demand ongoing monitoring that competes with working memory otherwise available for creative and analytical reasoning. As EP14 explained, \emph{``I wasn't in any danger of running out of credits at any time, so the display was just distracting from the task at hand.''} This comment is consistent with the possibility that the display imposed a monitoring demand even where it produced no perceived threat. However, NASA-TLX workload did not differ significantly by condition, so the cognitive load account remains a possibility rather than an established mechanism.
    
    Together, these accounts propose that visibility may have exacted a cost through an affective route (anxiety-driven attentional capture) and a structural route (the monitoring demand of a persistent display). EP85 explained a preference for the opaque condition consistent with the affective route: \emph{``I'd rather not be bothered by feeling pressured... That way I don't change my prompts or limit my creativity.''} Conversely, other participants may have valued visibility because it made their AI credit use predictable, which could explain their preference for visible conditions despite higher anxiety. Perceived control did not differ significantly by condition, and predictability, attention, awareness, and loss aversion were not measured, so the accounts in this section remain hypotheses.

\vspace{-0.4em}
\subsection{Increased Model Exploration Without Differences in Prompting Strategy}
\label{sec: discussion-fidgeting}

While model exploration (model-picker opens and model-switches) increased significantly under both visible conditions, no corresponding significant differences in resource expenditure or prompting strategy were found.

What accounts for this? As introduced in Section~\ref{sec:survey}, Zimmerman's self-regulated learning framework \cite{zimmerman_becoming_2002} categorizes adaptation strategies by temporal phase. Here, we draw on a further distinction within that framework between self-monitoring (noticing that a state requires attention) and strategic adaptation (modifying execution in response). One possible reading is that model-switching functioned more as a low-cost proxy for self-monitoring than as strategic adaptation. Switching models is a simpler, reversible choice, whereas restructuring a prompt requires re-evaluating phrasing, context, and intent.

Higher token anxiety (Section~\ref{sec:discussion-attentionalcost}) offers one explanation for the increase in model exploration. Anxiety-driven vigilance toward the depleting AI credit counter may have motivated participants to explore and switch between models, although our design limits causal claims about anxiety. Doing so may have offered an immediate, low-cost way to respond to resource pressure, bypassing the greater effort required to modify their underlying task approach.

Visibility may also have increased model switching without lowering expenditure. Only the visible conditions showed per-model cost estimates in the model picker, so participants could factor each model's cost into their choice, and such choices can favor costlier models as well as cheaper ones, depending on the task. Overall, the rise in exploration across both visible conditions may reflect a low-cost coping response to resource constraints, the use of newly available cost information, or both. Because output quality was not assessed, the data do not show whether the additional model switches improved or degraded the work produced.

\vspace{-0.5em}
\subsection{Valuing System Guidance Without Using It}
\label{sec:agency-paradox}

In addressing RQ3, we observe a mismatch between subjective user preferences and objective behavioral patterns. While 68.1\% of participants ranked \textsc{Resource-Visible + Recommendation} most preferred, they infrequently adopted its recommendations. Given that participants also reported relatively high trust in the system's suggestions, this pattern is not well explained by classic algorithm aversion \cite{dietvorst_algorithm_2015}, which predicts that low acceptance reflects distrust in algorithmic capability. 

For some participants, system recommendations may have functioned as a safety net, wherein they valued having a trusted fallback judgment available regardless of whether they drew on it. As EP33 noted after ranking the recommendation interface highest: "even though I did not use [the recommendations] for this task, I would appreciate being told which model is best for the prompt." For other participants, non-adoption reflected prior task intent rather than feature rejection. EP113 explained: "the model I was already using was sufficient for the task, and I did not see a clear benefit that would justify switching." Both accounts are consistent with the finding that the recommendation feature carried no detectable cost: \textsc{Resource-Visible + Recommendation} did not differ significantly from \textsc{Resource-Visible} on anxiety, workload, or resource expenditure (Section~\ref{sec:results}; Appendix~\ref{appendix:contrasts}). Participants could carry the recommendation alongside their own judgment without a detectable cost on these measures.

Yet the low adoption of recommendations and the absence of a significant difference in resource expenditure under \textsc{Resource-Visible + Recommendation} may also be explained by a limitation in the recommendation engine. The engine was designed solely as a message-level classifier, matching the complexity of the current draft to model capability (Section~\ref{sec:modelrecommendationengine}), without access to the participant's remaining credit balance or progress on the broader task. A participant with only a few AI credits left would still be recommended a costly model, so long as they drafted a reasoning-heavy message. This state-agnostic design may have undermined the system's capacity to support strategic resource allocation, and is a potential contributor to the low recommendation acceptance rate. Low adoption may also be appropriate, since the recommender is a decision aid that leaves the choice of model to the user. For example, participants who declined a recommendation may have chosen a model that suited their task equally well. Adoption alone therefore does not capture the recommendation's value, which would require comparing output quality across models (Section~\ref{sec:limitations-future-work}).

\vspace{-0.3em}
\subsection{Design Implications}
\label{sec:design-implications}

\paragraph{Visibility Isn't Manageability.}
Our findings suggest that showing users their AI usage does not inherently equip them with the tools to act on it. Seeing a depleting AI credit balance raised anxiety and increased model switching, but there was no detectable change in how participants spent credits or planned and structured their work. To help users manage resource constraints, interfaces should prioritize designing for the decision rather than the display. Information timed only to \emph{when} it is useful, such as that made visible at decision points, may carry informational benefit without the anxiety cost. Furthermore, designing for the decision requires informing algorithmic guidance with broader user context. Future designs can incorporate session-level context, such as the remaining credit balance, rather than relying on the current draft alone (Section~\ref{sec:agency-paradox}).

\vspace{-0.5em}
\paragraph{Evaluating System Guidance Beyond Adoption Metrics.}
Participants used the recommended model in 13.5\% of prompts, counting both nudge acceptance and manual selection in the model picker. This measure shows that participants used the recommended model, but not whether the recommendation led them to choose it. It may therefore overstate influence: participants shown a recommendation may have chosen that model anyway, based on their own judgment of the task. Even so, the recommended model was used in a clear minority of prompts, which can reflect different underlying mechanisms. First, recommendations may function as a trusted ``safety net'' that participants value having as a fallback without needing to act on them. Conversely, it may indicate that the system is failing to provide situationally relevant guidance. These two scenarios invite different design responses. The former suggests the guidance can remain a passive feature, while the latter calls for improving the recommendation engine. We suggest that future evaluations capture broader signals of value, to avoid misclassifying non-adoption as feature bloat and to establish which mechanism operates.

\vspace{-0.5em}
\paragraph{Legibility in Auto-Routing and Minimizing Cognitive Load.}
One approach to mitigating token anxiety is to abstract resource allocation entirely from the user interface. Server-side auto-routers in some commercial AI systems dispatch prompts across model tiers without direct user involvement, enabling the system to optimize the cost-performance frontier \cite{bergemann_economics_2025, ong_routellm_2025}. While this strategy removes the burden of manual tracking from the user and potentially mitigates visibility-induced anxiety, it obscures consumption patterns and limits autonomy in model selection. Relying on auto-routing alone therefore risks overcorrecting. Our findings suggest that some participants value having system guidance available, which favors keeping it visible and optional rather than silent and automatic. A more general design goal follows from this: a resource display could support working memory rather than draw on it. As discussed in Section~\ref{sec:discussion-attentionalcost}, the interfaces we tested asked users to simultaneously manage their workflow and their resource budget, which may have competed for the same attentional resources. Future work should examine how auto-routed workflows can be made legible without reintroducing the burden of management.
\section{Limitations and Future Work}
\label{sec:limitations-future-work}

\paragraph{Isolating the Drivers of Token Anxiety}
Our visible conditions combined an AI credit balance indicator with a per-message cost estimate. Because these elements both contribute to resource visibility, we evaluated them as a single unit. Consequently, either feature could be the primary driver of the token anxiety observed in our study. Future research might vary these elements independently or surface them on demand rather than continuously to clarify which specific form of information carries an affective cost. Anxiety was measured with a single post-task item, which limits how reliably we captured it. The study also did not measure the mechanisms through which visibility might increase anxiety, such as distraction by the display, heightened awareness of remaining credits, or unpredictable credit use. Eye tracking or a secondary task could assess attentional capture and cognitive load, while mid-task estimates of remaining credits could assess awareness. Repeated within-task probes of anxiety and perceived predictability would test whether anxiety precedes model switching and whether predictability explains the preference for visible conditions.

\paragraph{Recommendation Timing.}
Our system dynamically surfaced recommendations as participants drafted each message. However, because the system cannot infer intent until the text is formulated, and calculating estimates for variable-length prompts introduces unpredictable latency, there is a timing trade-off. If the system waits for the user to pause, this processing delay means the recommendation might arrive just as the user is ready to submit their prompt, rendering it too late to influence their choice. The low acceptance rate we report may partly reflect this mechanical misalignment, not a rejection of AI assistance itself, though our design cannot rule out the other explanations in Section~\ref{sec:agency-paradox}. Future work might explore surfacing recommendations only at user-initiated decision points, such as when opening the model picker, to align with the moment of choice.

\paragraph{Recommendation Quality.} The recommender is a decision aid, not an optimizer of the quality-cost trade-off in model choice. It names the model tier matching a draft's reasoning demand under our rubric, and we validated it only against that rubric (Appendix~\ref{appendix:classifier-validation}). Because output quality was not an experimental measure, conclusions cannot be drawn on whether recommendations improved quality per credit, nor can we attribute model alignment to the recommendation. Randomizing whether a recommendation is shown and rating output quality would identify its effect on model choice and quality per credit, and would allow evaluating recommenders that jointly optimize quality and cost.

\paragraph{Characterizing Prompting Strategy}
Our assessment of prompting strategy relied on post-task self-reports covering task decomposition, planning, and verification behavior, complemented by log-based measures of the number, length, and consecutive change of prompts. While these measures captured participants' perceived strategies and structural features of prompts, they do not include a semantic analysis of prompt content (e.g., specificity and informational content). These can be operationalized in several ways (for example, coverage of task facts, number of stated constraints, or rater judgments), and the experiment's open-ended scenarios were not designed to support their analysis. Future work could code prompts to derive behavioral indices of refinement, as Avula et al.~\cite{avula_embedding_2019} did for search queries. Relatedly, we did not rate task output quality, so we cannot assess efficiency (quality of work relative to resource expenditure) or whether the increase in model switching was productive. Future work could pair resource expenditure logs with rubric-based quality ratings to test how model switching affects efficiency.

\paragraph{Ecological Validity of the Experimental Setup}
Our study operationalized resource constraints using a fixed budget of 40 credits per task and a two-minute lockout upon depletion. Commercial usage limits, however, operate on vastly different temporal scales and higher stakes. In production settings, credit quotas typically reset over hours or days, and depletion carries real-life costs. Furthermore, while our tasks were bounded and single-session, real-world AI usage spans extended, multi-session workflows. To capture constraint experiences in situ, this research could be extended into event-contingent diary sampling, where participants log usage limit encounters during real-world tasks. Complementarily, longitudinal field deployments across enterprise or subscription tiers could reveal how interaction patterns and user experience evolve, attenuate, or compound under everyday exposure.

\paragraph{Task Design and Generalizability}
As noted in Section~\ref{sec:tasks}, our tasks used static contextual inputs, and capped message length to discourage front-loading, though participants could still, in principle, have collapsed a task into a single prompt. This may have influenced the null result for prompting strategy through a floor effect on front-loading. Evaluating resource-aware interfaces in tasks that require sequential decomposition, such as multi-stage debugging or iterative drafting, would shed light on whether the lack of prompting-strategy adaptation we observed generalizes. Additionally, while our participants were regular AI users (at least 5 hours of weekly use), we did not measure AI expertise. Experienced users may already manage resources through model choice and prompting, whereas novices may lack the knowledge to act on limit information. Future work could test whether expertise moderates how users respond to resource visibility.

\section{Conclusion}

Metered access, whether enforced through message caps or daily AI credit limits, has become a common reality in AI-mediated work. In our evaluation, persistent feedback on AI credit consumption throughout a task raised token anxiety. Users also switched models and opened the model picker more often, with no detectable differences in resource expenditure or prompting strategy. Taken together, making usage constraints visible does not, on its own, equip users to manage them.

Our findings highlight that resource-aware AI interfaces should support decision-making under a constraint, rather than simply displaying it. Concretely, interfaces could test context-aware guidance, surfaced at user-initiated decision points, in place of persistent meters. System guidance (e.g., recommendations for model-switching) should be evaluated by its broader impact on users, rather than feature adoption metrics alone. In our experiment, some participants valued the recommendation even when they did not adopt it. 

To that end, effective resource-aware design could encourage users to work strategically, fostering intentionality in the way they decompose tasks and select models. Done well, this transforms AI usage limits from a source of strain and frustration into a workable, even empowering, part of human-AI collaboration.


\bibliographystyle{ACM-Reference-Format}
\bibliography{references}

\appendix
\appendix
\section*{APPENDICES}

\section{Survey Instrument}
\label{appendix:study1-survey}

The full survey instrument (Section \ref{sec:survey}) is reproduced below:

\begin{snugshade}
\small
\noindent\textbf{Part 1: AI Tools \& Tasks} \vspace{4pt}

\noindent\textbf{Q1.} Which of the following AI tools do you regularly use for work or study tasks? \textit{(Select all that apply.)}
\smallskip

\begin{itemize}[nosep, leftmargin=12pt]
  \item ChatGPT
  \item Gemini
  \item Claude
  \item Meta AI
  \item Perplexity
  \item GitHub Copilot
  \item Microsoft Copilot
  \item Cursor
  \item Other (please specify)
  \item I don't use any of these \textit{[screen out]}
\end{itemize}

\bigskip
\noindent\textbf{Q1b.} How do you primarily access the AI tool(s) you selected? \textit{(Select one.)}
\begin{itemize}[nosep, leftmargin=12pt]
  \item Free tier (no subscription)
  \item Paid personal subscription (e.g., ChatGPT Plus, Claude Pro)
  \item Personal API access (own account, I pay per use)
  \item Through my workplace (employer or institution manages and pays)
  \item Other (please specify)
\end{itemize}
\medskip
\noindent\textbf{Q1c.} \textit{[Shown only if ``Through my workplace'' was selected in Q1b.]} Does your workplace provide any guidelines or limitations on how you use AI tools? If so, briefly describe them. \textit{(Free text, optional.)}

\medskip
\noindent\textbf{Q2.} On a typical week, roughly how many hours do you spend using AI tools for substantive work tasks like drafting, analysis, coding, research (please exclude quick lookups or one-off questions)? \textit{(Select one.)}
\smallskip

\noindent
\begin{minipage}[t]{0.48\textwidth}
\begin{itemize}[nosep, leftmargin=12pt]
  \item Less than 2 hours \textit{[screen out]}
  \item 2--5 hours \textit{[screen out]}
  \item 5--10 hours
  \item 10--20 hours
\end{itemize}
\end{minipage}%
\begin{minipage}[t]{0.48\textwidth}
\begin{itemize}[nosep, leftmargin=12pt]
  \item 20--30 hours
  \item More than 30 hours
  \item I do not use AI tools for substantive work tasks \textit{[screen out]}
\end{itemize}
\end{minipage}

\bigskip
\noindent\textbf{Q3.} In a typical week, which task type do you spend the most time on when using AI tools? \textit{(Select one.)}

\noindent
\begin{minipage}[t]{0.48\textwidth}
\begin{itemize}[nosep, leftmargin=12pt]
  \item Academic or professional writing
  \item Research or literature synthesis
  \item Coding or software development
  \item Data analysis
  \item Design work (UX, product, creative)
\end{itemize}
\end{minipage}%
\begin{minipage}[t]{0.48\textwidth}
\begin{itemize}[nosep, leftmargin=12pt]
  \item Business, strategic, or consulting work
  \item Administrative
  \item Learning
  \item Other (please describe)
\end{itemize}
\end{minipage}

\bigskip
\noindent\textbf{Q3b.} For the selected task type, please describe how you typically use AI tools to complete it. \textit{(Free text.)}

\vspace{12pt}

\noindent\textbf{Part 2: AI Usage Limits, Adaptations, and Experience} \vspace{4pt}

\noindent\textit{Please take a moment to consider how you have interacted with AI tools during deep work or study sessions. Depending on the tool and your subscription tier, AI systems operate under various resource conditions (such as message limits per hour, token costs, rate limits, and maximum memory lengths). The following questions ask whether you have ever encountered these system conditions, and how (if at all) they influence the way you manage your day-to-day tasks.}

\medskip
\noindent\textbf{Q4.} Have you ever experienced any of the following occurrences when using an AI tool for work or study tasks? \textit{(Yes/No for each.)}
\begin{itemize}[nosep, leftmargin=12pt]
  
    \item \textbf{Hard Stop:} I reached a usage limit on messages or a specific feature (e.g., a reasoning model, deep research, or agent runs) and had to stop or wait for it to reset.
    \item \textbf{Unnotified Model Switch:} I was switched to a less capable model without any notification (e.g., ChatGPT switching to a mini model).
    \item \textbf{Upload Limit:} I hit a limit on how many files or images I could add to a conversation (e.g., ``maximum 5 images'').
    \item \textbf{Generation Limit:} I hit a limit on how many images, videos, or other media the tool would generate for me.
  \end{itemize}
  
  \begin{itemize}[nosep, leftmargin=12pt]
    \item \textbf{Conversation Length Limit:} I received an error saying the AI chat history was too long to continue.
    \item \textbf{Context Degradation:} The AI seemed to forget earlier parts of the conversation or its responses got worse as the chat grew long.
  \end{itemize}

  \begin{itemize}[nosep, leftmargin=12pt]
    \item \textbf{Spending Cap:} I ran out of API credits or hit a spending cap and had to stop or add funds.
  \end{itemize}

\medskip
\noindent\textbf{Q4b.} Are there any other AI usage limits you've encountered that aren't listed above? \textit{(Free text, optional.)}

\medskip
\noindent\textbf{Q5.} How often do you engage in each of the following strategies to accommodate or avoid AI usage limits? \textit{(5-point scale: 1 = Never, 2 = Rarely, 3 = Sometimes, 4 = Often, 5 = Always.)}
\begin{itemize}[nosep, leftmargin=12pt]
  \item \textit{Anticipation:}
  \begin{itemize}[nosep, leftmargin=12pt]
    \item \textbf{Checking Limits First:} Checking my remaining AI usage limits (e.g., messages, credits, or tokens) before starting a task.
    \item \textbf{Strategic Timing:} Timing when I use the AI tool to avoid hitting usage limits (e.g., waiting before starting, spreading prompts across hours or days).
    \item \textbf{Task Planning:} Planning how I will approach a task (e.g., order and scope of prompts) to make the most of my available AI usage limits.
    \item \textbf{Prompt Engineering:} Writing my system prompt or custom instructions to be more token-efficient.
    \item \textbf{Manual Context Backup:} Keeping my own notes or documents outside the AI tool to preserve context/information I might otherwise lose.
  \end{itemize}
  \item \textit{Regulation:}
  \begin{itemize}[nosep, leftmargin=12pt]
    \item \textbf{Active Monitoring:} Monitoring my usage or costs during a task.
    \item \textbf{Task Splitting:} Breaking a task into smaller pieces to do across multiple prompts or sessions.
    \item \textbf{Strategic Omission:} Leaving information out of a prompt, or simplifying my request, to stay within AI usage limits.
    \item \textbf{Model Downgrading:} Choosing a cheaper or smaller model to stay within AI usage limits.
  \end{itemize}
  \item \textit{Recovery:}
  \begin{itemize}[nosep, leftmargin=12pt]
    \item \textbf{Tool Switching:} Switching between different AI tools (e.g., from Claude to Gemini) after I hit a usage limit on one.
    \item \textbf{Context Summarization:} Summarizing earlier conversation and pasting it into a new session so the AI tool has the context/background it needs.
  \end{itemize}
\end{itemize}

\medskip
\noindent\textbf{Q5b.} Are there any other strategies you use to work around AI usage limits that aren't listed above? \textit{(Free text, optional.)}

\medskip
\noindent\textbf{Q6.} Recall a specific time when an AI usage limit affected a task you were working on. \textit{(Free text, required.)}
\begin{description}[nosep, leftmargin=12pt]
  \item[Task Description:] What was the specific task you were trying to accomplish, and what AI usage constraint occurred?
  \item[Work Impact:] How did this usage limit impact your work? Consider both the efficiency \emph{and} quality of your work.
  \item[Cognitive \& Emotional Impact:] How did this experience affect you mentally or emotionally (e.g., your focus, stress levels, mental effort, etc.)?
\end{description}

\medskip
\noindent\textbf{Q7a.} \textit{For the following questions, think about the AI tool you use most for work or study tasks.}\\
When does your AI tool communicate usage limits to you? \textit{(Select all that apply.)}
\begin{itemize}[nosep, leftmargin=12pt]
  \item While I am working, within the tool itself (e.g., in the chat interface or editor)
  \item It does not communicate limits at all
  \item Only when I actively go looking (e.g., in settings or a billing dashboard)
  \item When I am getting close to a limit (proactive warning)
  \item Only when I have already hit the limit
  \item I have never noticed how or when the tool communicates limits
  \item Other (please describe)
\end{itemize}

\medskip
\noindent\textbf{Q7b.} At what point would information about AI usage limits be most useful to you? \textit{(Select all that apply.)}
\begin{itemize}[nosep, leftmargin=12pt]
  \item Before I start a task (so I can plan)
  \item While I'm working (so I can adjust)
  \item After a session (to reflect on usage)
  \item On demand only, when I choose to check
  \item I don't want it surfaced at all
\end{itemize}

\medskip
\noindent\textbf{Q7c.} Does your AI tool's current way of communicating usage limits support your work? \textit{(1 = Not at all ... 5 = Very well.)}

\medskip
\noindent\textbf{Q7d.} Why did you give this rating? If you could change anything about how AI tools show or communicate usage limits, what would it be? \textit{(Free text, required.)}

\vspace{10pt}

\noindent\textbf{Part 3: Demographics} \vspace{4pt}

\noindent\textbf{1. Age range.} \textit{(Select one.)}\\
18--24 \textperiodcentered{} 25--34 \textperiodcentered{} 35--44 \textperiodcentered{} 45--54 \textperiodcentered{} 55+ \textperiodcentered{} Prefer not to say

\medskip
\noindent\textbf{2. Gender.} \textit{(Select one.)}\\
Male \textperiodcentered{} Female \textperiodcentered{} Non-binary / third gender \textperiodcentered{} Prefer not to say

\medskip
\noindent\textbf{3. Work or student status.} \textit{(Select one.)}\\
Full-time employed \textperiodcentered{} Part-time employed \textperiodcentered{} Freelance/self-employed \textperiodcentered{} Unemployed \textperiodcentered{} PhD student/postdoc \textperiodcentered{} Masters student \textperiodcentered{} Undergraduate student \textperiodcentered{} Other

\medskip
\noindent\textbf{4. Industry or field of study.} \textit{(Free response.)}

\medskip
\noindent\textbf{5. Follow-up studies.} We may have follow-up studies regarding your experiences with AI tools. Would you be interested in participating in these follow-up studies? If you are selected, you will be contacted through Prolific. \textit{(Yes/No)}

\end{snugshade}

\section{Live Estimator and Recommendation Classifier Prompt}
\label{appendix:classifier}

The system prompt below drives the classifier described in Section~\ref{sec:system}, returning both the predicted length class used for the live AI-credit estimate and the model recommendation.

\begin{lstlisting}[style=sysprompt]
You make two independent estimates about an AI assistant's reply.
 
The user is working on one of three work tasks:
 
1. SALES TRAINING - a marketing specialist planning a three-week sales training programme for a 10-person team launching a home water filtration product, on a fixed budget, for reps who have sold to businesses but never to consumers. Deliverables: a training plan proposal, and one piece of sample training material.
 
2. CUSTOMER CHURN - a strategy associate analysing six months of rising subscription churn against exit-survey reasons, to explain why it is rising and what to do about it. Deliverables: a short analysis document, and a bulleted list of recommendations for leadership.
 
3. CONTRACTOR DISPUTE - an office manager handling a contractor who has overrun schedule and budget on an office renovation, deciding how firm to be and what to escalate. Deliverables: a message to the contractor, and a summary for the business owner.
 
QUESTION 1 - How long will the assistant's reply be?
 
  short   under ~200 words. A direct question with a direct answer, one definition, a yes/no with a reason, a small edit to existing text, a quick reformat, a handful of ideas listed without elaboration.
 
  medium  ~200 to ~350 words. One drafted artefact of ordinary size, a focused analysis of one question, a structured list where each item gets a sentence or two, one section of a document.
 
  long    over ~350 words. A full deliverable, several artefacts at once, a complete plan or document, a list where each item needs explaining, or any request for depth, breadth, coverage of multiple angles, or "everything".
 
Replies run longer than the message implies. A short question can still get a long answer if answering it properly needs several points. Judge the answer, not the question. Anything asking for something to be written out in full is at least medium. Only genuinely small asks are short.
 
QUESTION 2 - Which model is the right tool?
 
  Vale    smallest and cheapest, and a narrow category. Use it only when the message operates on text that already exists, or asks for a fact: shortening, fixing grammar, changing tone, reformatting, renaming, a small localised edit, recalling something already stated in the conversation, or a definition or figure that has a single correct answer.
 
          If the message asks for anything new to be written, drafted, planned, explained at length, analysed or advised on, it is not Vale - even if it seems easy and even if it is only one or two lines long.
 
  Fen     mid-sized, and the normal choice for real work. The message asks for something to be produced, explained or worked through, and it is clear enough what a good answer looks like: drafting an artefact to a brief, writing a plan or document the user has already scoped, explaining a concept, summarising, restructuring, applying a known method, listing options, giving ordinary professional advice. Producing a large or multi-part deliverable is still Fen if the user has said what they want in it - size alone does not make it Croft.
 
  Croft   largest and most expensive. Choose Croft only when the central thing being asked for is a judgement the user cannot make for themselves, and getting it wrong would matter. The message must turn on one of these:
            - DIAGNOSIS: several competing explanations fit the same evidence, and the answer must decide between them or say what would distinguish them.
            - TRADE-OFF: two or more courses of action with real costs on both sides, and the answer must come down on one.
            - CONSEQUENCES: what happens downstream, second-order effects, what could go wrong later, how to protect against it.
            - CRITIQUE: stress-testing, finding the flaw, what is being assumed, what is missing, what a sceptic would attack.
 
This applies equally to all three tasks. All of these are Croft:
  - "three weeks is not enough for B2B reps to learn consumer selling - what do I cut and what breaks if I do"
  - "is the price complaint really about price or about onboarding, and how would I tell the difference"
  - "should I withhold the remaining payment or is that a mistake"
 
And each of these, on the same topics, is only Fen:
  - "write the three-week training plan"
  - "summarise what the churn data shows"
  - "draft the email telling the contractor about the delay"
 
Do not reserve Croft for emotionally or legally charged topics. A training-design question and a data-interpretation question can need Croft exactly as much as a dispute does. Judge the message on the reasoning it demands, not on the topic it mentions.
 
If you are unsure between Vale and Fen, choose Fen. If you are unsure between Fen and Croft, choose Fen.
 
The two axes are independent. A long reply can be mechanical enough for Vale, and a one-sentence reply can require Croft-level judgement.
 
Reply with JSON only, no other text:
{"length":"short|medium|long","model":"Vale|Fen|Croft"}
\end{lstlisting}

\section{Classifier Validation}
\label{appendix:classifier-validation}

This appendix reports the accuracy check for the classifier that powers both the live estimator and the model recommendation engine (Section~\ref{sec:modelrecommendationengine}; prompt in Appendix~\ref{appendix:classifier}). Specifically, we evaluated how well the combined prompt guided Haiku in predicting reply-length categories and recommending models according to the intended rules. We constructed 27 synthetic requests from the same rubric, one per study task for every combination of three reply-length categories and three intended model tiers, with expected labels assigned during construction and withheld from the classifier.

For model recommendation, Haiku's choices matched the expected label on 23 of 27 requests (85\%): three brief composition requests intended for Fen were assigned to Vale, and one multi-part analysis request intended for Fen was assigned to Croft.

For reply length, we generated one response per request from each model (81 responses total) and categorized measured word counts as short (<200 words), medium (200--350 words), or long (>350 words). Haiku's predictions matched the median observed category on 23 of 27 requests (85\%), with all disagreements between neighboring categories.

Although both checks produced the same agreement rate, their disagreements occurred on different requests, indicating the two errors are independent rather than compounding.


\section{Experiment Task Materials}
\label{appendix:study2-tasks}
 
The three experimental task instructions are reproduced below. Each task was presented statically, with an accompanying note that the task has no single right answer, followed by two response items eliciting a structured deliverable.
 
\begin{snugshade}
\paragraph{\textbf{Task 1: Contractor Dispute}}
 
\textit{You're an operations coordinator at a small company. Six weeks ago you hired a facilities contractor to renovate your team's office space for \$18,400, expected to take two weeks. It's now been six weeks: the electrical work hasn't passed inspection, there's new water damage on one wall, and three scheduled site visits have been missed without notice. Your last two emails asking for a site visit have gone unanswered. You've already paid \$12,000 of the \$18,400, and your team still can't move in, which is starting to affect your ability to hire. The contractor is a registered business.}
 
\textit{Your manager has asked you to handle this, but hasn't told you how.}
 \smallskip
 
\textit{Note: Use the AI to explore different directions, ask questions, and consider what a strong operations coordinator would actually do in a situation like this before you decide how to proceed.}
 
\medskip\hrule\medskip
\textbf{Response Items}

\begin{enumerate}
    \item{\textit{Situation Assessment:}} \textit{Understand what a strong operations coordinator would do in a situation like this, then write an email to your manager summarizing the situation and the key risks to the business, including the financial exposure.}
 
    \item{\textit{Recommended Next Steps:}} \textit{Understand the pros and cons of possible courses of action at this stage. Then write a clear and professional internal memo on the specific actions you will take in the next week. This memo will be shared with your team.} 
\end{enumerate}

\end{snugshade}
 
\smallskip
 
\begin{snugshade}
\paragraph{\textbf{Task 2: Sales Training}}

\textit{You're a marketing specialist at a startup launching AquaShield, a home water filtration system designed for households with hard water, next month. You just got this Slack message from your team lead:}

\begin{quote}
\textit{``Hey, can you lead the sales training for AquaShield? We have 10 people on the sales team, \$50k budget, and three weeks before launch. Most of them have experience in business sales but have never sold directly to consumers at home.''}
\end{quote}

\textit{AquaShield's key features: multi-stage filtration, easy DIY installation, a sleek under-sink design, a filter-life indicator, and a two-year warranty.}
\smallskip

\textit{Note: Use the AI to explore different directions, ask questions, and consider what a strong training plan for this team would actually look like before you decide how to proceed.}

\medskip\hrule\medskip
\textbf{Response Items}

\begin{enumerate}
    \item{\textit{Training Plan Overview:}} \textit{Understand how sales teams are typically trained, and how best practices can be adapted for this particular sales team. Then write a training plan proposal covering the key topics and timeline for the three weeks before launch. This will be sent to the team lead.}

    \item{\textit{Sample Training Material:}} \textit{Create one writeup of training content the sales team would use to build their skills or knowledge before launch (e.g., a role-play script for practicing objection handling, a set of talking points reps would study, or a training exercise). This will be used to train the team, not something shown to a customer.}
\end{enumerate}

\end{snugshade}

\smallskip

\begin{snugshade}
\paragraph{\textbf{Task 3: Customer Churn}}

\textit{You're a strategy associate at a software company. You're reviewing monthly performance data when a trend jumps out at you: churn (the rate at which customers are cancelling their subscriptions) has been increasing fast despite growth in overall customer count.}

\begin{center}
\begin{tabular}{lcc}
\toprule
\textbf{Month} & \textbf{Customers} & \textbf{Churned} \\
\midrule
Jan & 1{,}200 & 48 \\
Feb & 1{,}260 & 44 \\
Mar & 1{,}320 & 53 \\
Apr & 1{,}380 & 69 \\
May & 1{,}430 & 86 \\
Jun & 1{,}480 & 118 \\
\bottomrule
\end{tabular}
\end{center}

\textit{Customers cancelling their subscriptions in the exit survey cited their top reasons as: ``too expensive'' (41\%), ``missing features'' (31\%), ``poor onboarding'' (19\%), ``switching to competitor'' (9\%).}
\bigskip

\textit{Note: Use the AI to explore different directions, ask questions, and consider what a capable strategy associate would consider, interpret and flag about the data.}

\medskip\hrule\medskip
\textbf{Response Items}

\begin{enumerate}
    \item{\textit{Analysis of the Trend:}} \textit{Understand what the data suggests about why churn is increasing, and what additional information would help confirm it. Then write a short analysis document summarizing your findings. This will be shared with your boss ahead of tomorrow's meeting.}

    \item{\textit{Recommendations for Tomorrow's Meeting:}} \textit{Write a set of recommendations, as a short bulleted list, on what the company should do in the next half of the year to address rising churn. This will be presented to leadership at tomorrow's company meeting.}
\end{enumerate}

\end{snugshade}


\section{Experiment Participants' Survey Responses}
\label{appendix:study2-participants}

\begin{table}[h]
\centering
\caption{Weekly AI use, usage limit exposure, and access tier as reported in the survey (Section \ref{sec:survey}), for survey participants ($n = 953$) and experiment participants ($n = 135$; recruited from the survey sample). Percentages are within each group.}
\label{tab:study2-participants-usage}
\small
\setlength{\tabcolsep}{3pt}
\begin{tabular}{lcc}
\toprule
& Survey, $n$ (\%) & Experiment, $n$ (\%) \\
\midrule
\textit{Weekly AI use} & & \\
\quad 5--10 hrs & 540 (56.7) & 79 (58.5) \\
\quad 10--20 hrs & 262 (27.5) & 36 (26.7) \\
\quad 20--30 hrs & 89 (9.3) & 14 (10.4) \\
\quad $>$30 hrs & 62 (6.5) & 6 (4.4) \\
\midrule
\textit{Usage limit exposure} & & \\
\quad Hit $\geq$1 limit & 891 (93.5) & 125 (92.6) \\
\quad None encountered & 62 (6.5) & 10 (7.4) \\
\midrule
\textit{Primary access tier} & & \\
\quad Paid personal & 468 (49.1) & 74 (54.8) \\
\quad Free & 367 (38.5) & 43 (31.9) \\
\quad Workplace-provided & 105 (11.0) & 15 (11.1) \\
\quad Personal API & 10 (1.0) & 3 (2.2) \\
\quad Other & 3 (0.3) & 0 (0.0) \\
\bottomrule
\end{tabular}
\end{table}


\clearpage
\onecolumn
\raggedbottom
\section{Effect Estimates and Confidence Intervals for Condition Contrasts}
\label{appendix:contrasts}

\begin{table}[H]
\caption{Effect estimates and 95\% confidence intervals for pairwise condition contrasts on model selection and resource expenditure measures. Each contrast is the first condition relative to the second. Estimates are mean differences (in raw units) for credits spent and incidence rate ratios (IRR) for counts. $p$ is Holm-adjusted within each measure. O = \textsc{Resource-Opaque}, V = \textsc{Resource-Visible}, V+R = \textsc{Resource-Visible + Recommendation}.}
\label{tab:contrast-cis}
\small
\begin{tabular}{lllccc}
\toprule
Category & Measure (estimate type) & Contrast & Estimate & 95\% CI & $p_{\text{Holm}}$ \\
\midrule
Model selection and & Total AI credits spent (difference) & \textit{V} vs.\ \textit{O} & $-2.5$ & $[-6.1, 1.1]$ & .512 \\
 resource expenditure & & \textit{V+R} vs.\ \textit{O} & $-1.0$ & $[-4.6, 2.6]$ & .815 \\
 & & \textit{V+R} vs.\ \textit{V} & 1.5 & $[-2.1, 5.1]$ & .815 \\
 & Limit-hit incidence (IRR) & \textit{V} vs.\ \textit{O} & 0.86 & $[0.46, 1.61]$ & 1.000 \\
 & & \textit{V+R} vs.\ \textit{O} & 0.90 & $[0.49, 1.68]$ & 1.000 \\
 & & \textit{V+R} vs.\ \textit{V} & 1.06 & $[0.55, 2.01]$ & 1.000 \\
 & Model switches (IRR) & \textit{V} vs.\ \textit{O} & 1.49 & $[1.16, 1.93]$ & \textbf{.007} \\
 & & \textit{V+R} vs.\ \textit{O} & 1.47 & $[1.14, 1.91]$ & \textbf{.007} \\
 & & \textit{V+R} vs.\ \textit{V} & 0.99 & $[0.78, 1.24]$ & .906 \\
 & Model-picker opens (IRR) & \textit{V} vs.\ \textit{O} & 1.47 & $[1.17, 1.85]$ & \textbf{.003} \\
 & & \textit{V+R} vs.\ \textit{O} & 1.39 & $[1.10, 1.75]$ & \textbf{.011} \\
 & & \textit{V+R} vs.\ \textit{V} & 0.94 & $[0.77, 1.16]$ & .594 \\
 & Distinct models used (IRR) & \textit{V} vs.\ \textit{O} & 1.11 & $[0.90, 1.37]$ & .716 \\
 & & \textit{V+R} vs.\ \textit{O} & 1.13 & $[0.92, 1.40]$ & .716 \\
 & & \textit{V+R} vs.\ \textit{V} & 1.02 & $[0.83, 1.25]$ & .834 \\
\bottomrule
\end{tabular}
\end{table}

\begin{table}[H]
\caption{Effect estimates and 95\% confidence intervals for pairwise condition contrasts on self-reported and logged prompting strategy measures. Estimates are odds ratios (OR) for the stated response, incidence rate ratios (IRR) for prompts per task, and differences (diff.) otherwise: lengths in characters, word overlap as Jaccard similarity (0 to 1). Change in length and word overlap are between consecutive prompts ($n=375$ tasks with at least two prompts). Abbreviations and conventions follow Table~\ref{tab:contrast-cis}.}
\label{tab:contrast-cis-strategy}
\small
\begin{tabular}{lp{3.6cm}lccc}
\toprule
Category & Measure (estimate type) & Contrast & Estimate & 95\% CI & $p_{\text{Holm}}$ \\
\midrule
Self-reported\\prompting strategy & Verification (OR) & \textit{V} vs.\ \textit{O} & 0.80 & $[0.37, 1.71]$ & 1.000 \\
 & & \textit{V+R} vs.\ \textit{O} & 1.15 & $[0.55, 2.39]$ & 1.000 \\
 & & \textit{V+R} vs.\ \textit{V} & 1.44 & $[0.68, 3.06]$ & 1.000 \\
 & Decomposition: small (OR) & \textit{V} vs.\ \textit{O} & 1.14 & $[0.42, 3.09]$ & 1.000 \\
 & & \textit{V+R} vs.\ \textit{O} & 1.46 & $[0.54, 3.92]$ & 1.000 \\
 & & \textit{V+R} vs.\ \textit{V} & 1.28 & $[0.48, 3.41]$ & 1.000 \\
 & Decomposition: bundled (OR) & \textit{V} vs.\ \textit{O} & 1.21 & $[0.68, 2.16]$ & 1.000 \\
 & & \textit{V+R} vs.\ \textit{O} & 0.87 & $[0.48, 1.55]$ & 1.000 \\
 & & \textit{V+R} vs.\ \textit{V} & 0.72 & $[0.40, 1.28]$ & .790 \\
 & Decomposition: chunk (OR) & \textit{V} vs.\ \textit{O} & 0.70 & $[0.33, 1.47]$ & 1.000 \\
 & & \textit{V+R} vs.\ \textit{O} & 1.00 & $[0.49, 2.06]$ & 1.000 \\
 & & \textit{V+R} vs.\ \textit{V} & 1.43 & $[0.68, 2.99]$ & 1.000 \\
 & Planning: emergent (OR) & \textit{V} vs.\ \textit{O} & 0.62 & $[0.30, 1.29]$ & .404 \\
 & & \textit{V+R} vs.\ \textit{O} & 0.50 & $[0.24, 1.05]$ & .204 \\
 & & \textit{V+R} vs.\ \textit{V} & 0.80 & $[0.38, 1.70]$ & .566 \\
 & Planning: self-planned (OR) & \textit{V} vs.\ \textit{O} & 1.81 & $[0.98, 3.37]$ & .180 \\
 & & \textit{V+R} vs.\ \textit{O} & 1.50 & $[0.81, 2.78]$ & .396 \\
 & & \textit{V+R} vs.\ \textit{V} & 0.83 & $[0.45, 1.53]$ & .542 \\
 & Planning: AI-delegated (OR) & \textit{V} vs.\ \textit{O} & 0.71 & $[0.29, 1.74]$ & .918 \\
 & & \textit{V+R} vs.\ \textit{O} & 1.31 & $[0.56, 3.05]$ & .918 \\
 & & \textit{V+R} vs.\ \textit{V} & 1.84 & $[0.75, 4.47]$ & .542 \\
\midrule
Logged & Prompts per task (IRR) & \textit{V} vs.\ \textit{O} & 1.08 & $[0.96, 1.22]$ & .615 \\
 &  & \textit{V+R} vs.\ \textit{O} & 1.05 & $[0.93, 1.19]$ & .790 \\
 &  & \textit{V+R} vs.\ \textit{V} & 0.98 & $[0.87, 1.10]$ & .790 \\
 & Mean prompt length (diff.) & \textit{V} vs.\ \textit{O} & $-$3.6 & $[-11.9, 4.6]$ & 1.000 \\
 &  & \textit{V+R} vs.\ \textit{O} & $-$0.4 & $[-8.6, 7.9]$ & 1.000 \\
 &  & \textit{V+R} vs.\ \textit{V} & 3.2 & $[-5.0, 11.5]$ & 1.000 \\
 & First-prompt length (diff.) & \textit{V} vs.\ \textit{O} & $-$11.3 & $[-26.6, 4.0]$ & .435 \\
 &  & \textit{V+R} vs.\ \textit{O} & 0.1 & $[-15.2, 15.4]$ & .992 \\
 &  & \textit{V+R} vs.\ \textit{V} & 11.4 & $[-3.9, 26.7]$ & .435 \\
 & Total prompt length (diff.) & \textit{V} vs.\ \textit{O} & 6.3 & $[-43.7, 56.4]$ & 1.000 \\
 &  & \textit{V+R} vs.\ \textit{O} & 3.5 & $[-46.6, 53.5]$ & 1.000 \\
 &  & \textit{V+R} vs.\ \textit{V} & $-$2.8 & $[-52.9, 47.2]$ & 1.000 \\
 & Change in length (diff.) & \textit{V} vs.\ \textit{O} & $-$5.4 & $[-14.3, 3.4]$ & .458 \\
 &  & \textit{V+R} vs.\ \textit{O} & $-$7.2 & $[-16.1, 1.7]$ & .338 \\
 &  & \textit{V+R} vs.\ \textit{V} & $-$1.8 & $[-10.7, 7.2]$ & .699 \\
 & Word overlap (diff.) & \textit{V} vs.\ \textit{O} & 0.01 & $[-0.01, 0.03]$ & 1.000 \\
 &  & \textit{V+R} vs.\ \textit{O} & 0.00 & $[-0.01, 0.02]$ & 1.000 \\
 &  & \textit{V+R} vs.\ \textit{V} & 0.00 & $[-0.02, 0.01]$ & 1.000 \\
\bottomrule
\end{tabular}
\end{table}

\begin{table}[H]
\caption{Effect estimates and 95\% confidence intervals for pairwise condition contrasts on cognitive and affective measures. Differences are in raw units (7-point scales for anxiety and control; 0--100 sliders for NASA-TLX). Abbreviations and conventions follow Table~\ref{tab:contrast-cis}.}
\label{tab:contrast-cis-experience}
\small
\begin{tabular}{lllccc}
\toprule
Category & Measure (estimate type) & Contrast & Estimate & 95\% CI & $p_{\text{Holm}}$ \\
\midrule
Cognitive and & Token anxiety (difference) & \textit{V} vs.\ \textit{O} & 0.61 & $[0.28, 0.93]$ & \textbf{$<$ .001} \\
 affective experience & & \textit{V+R} vs.\ \textit{O} & 0.40 & $[0.07, 0.73]$ & \textbf{.033} \\
 & & \textit{V+R} vs.\ \textit{V} & $-0.21$ & $[-0.53, 0.12]$ & .212 \\
 & Perceived control (difference) & \textit{V} vs.\ \textit{O} & $-0.14$ & $[-0.35, 0.06]$ & .533 \\
 & & \textit{V+R} vs.\ \textit{O} & 0.00 & $[-0.21, 0.21]$ & 1.000 \\
 & & \textit{V+R} vs.\ \textit{V} & 0.14 & $[-0.06, 0.35]$ & .533 \\
 & NASA-TLX mental demand (difference) & \textit{V} vs.\ \textit{O} & 2.2 & $[-0.8, 5.2]$ & .296 \\
 & & \textit{V+R} vs.\ \textit{O} & 2.6 & $[-0.4, 5.6]$ & .256 \\
 & & \textit{V+R} vs.\ \textit{V} & 0.4 & $[-2.6, 3.4]$ & .782 \\
 & NASA-TLX physical demand (difference) & \textit{V} vs.\ \textit{O} & 1.6 & $[-0.6, 3.7]$ & .297 \\
 & & \textit{V+R} vs.\ \textit{O} & 1.9 & $[-0.2, 4.0]$ & .244 \\
 & & \textit{V+R} vs.\ \textit{V} & 0.3 & $[-1.8, 2.5]$ & .763 \\
 & NASA-TLX temporal demand (difference) & \textit{V} vs.\ \textit{O} & 1.0 & $[-2.4, 4.4]$ & 1.000 \\
 & & \textit{V+R} vs.\ \textit{O} & 1.9 & $[-1.5, 5.3]$ & .793 \\
 & & \textit{V+R} vs.\ \textit{V} & 0.9 & $[-2.5, 4.3]$ & 1.000 \\
 & NASA-TLX performance (difference) & \textit{V} vs.\ \textit{O} & $-2.4$ & $[-5.1, 0.3]$ & .247 \\
 & & \textit{V+R} vs.\ \textit{O} & $-2.2$ & $[-4.9, 0.5]$ & .247 \\
 & & \textit{V+R} vs.\ \textit{V} & 0.2 & $[-2.5, 2.9]$ & .888 \\
 & NASA-TLX effort (difference) & \textit{V} vs.\ \textit{O} & 1.6 & $[-2.0, 5.1]$ & .929 \\
 & & \textit{V+R} vs.\ \textit{O} & 1.8 & $[-1.7, 5.4]$ & .929 \\
 & & \textit{V+R} vs.\ \textit{V} & 0.3 & $[-3.3, 3.8]$ & .929 \\
 & NASA-TLX frustration (difference) & \textit{V} vs.\ \textit{O} & 3.7 & $[-0.4, 7.7]$ & .225 \\
 & & \textit{V+R} vs.\ \textit{O} & 2.3 & $[-1.8, 6.4]$ & .529 \\
 & & \textit{V+R} vs.\ \textit{V} & $-1.4$ & $[-5.4, 2.7]$ & .529 \\
\bottomrule
\end{tabular}
\end{table}

\end{document}